\documentclass[letterpaper,journal]{IEEEtran}
\usepackage[T1]{fontenc}
\usepackage{cite,amsmath,amssymb,graphicx,booktabs,array,tabularx,url,xspace}
\usepackage{algorithm,algpseudocode}
\usepackage{tikz}
\usetikzlibrary{arrows.meta,shapes.geometric}
\usepackage[hidelinks]{hyperref}
\usepackage{orcidlink}
\usepackage[acronym]{glossaries}
\glsdisablehyper

\newacronym{cti}{CTI}{Cyber Threat Intelligence}
\newacronym{ilp}{ILP}{Integer Linear Programming}
\newacronym[
    shortplural={IoCs},
    longplural={Indicators of Compromise}
]{ioc}{IoC}{Indicator of Compromise}
\newacronym{hspl}{HSPL}{High-level Security Policy Language}
\newacronym{mspl}{MSPL}{Medium-level Security Policy Language}
\newacronym{scm}{SCM}{Security Capability Model}
\newacronym{clips}{CLIPS}{C Language Integrated Production System}
\newacronym{tosca}{TOSCA}{Topology and Orchestration Specification for Cloud Applications}

\newcommand{\kirane}{KIRANE\xspace}
\newcommand{\cti}{\gls{cti}\xspace}
\newcommand{\ilp}{\gls{ilp}\xspace}
\newcommand{\ioc}{\gls{ioc}\xspace}
\newcommand{\iocs}{\glspl{ioc}\xspace}
\newcommand{\hspl}{\gls{hspl}\xspace}
\newcommand{\mspl}{\gls{mspl}\xspace}
\newcommand{\scm}{\gls{scm}\xspace}
\newcommand{\clips}{\gls{clips}\xspace}
\newcommand{\tosca}{\gls{tosca}\xspace}
\newcommand{\pair}{node--control pair\xspace}
\newcommand{\pairs}{node--control pairs\xspace}

\hypersetup{
    pdftitle={Knowledge-Driven Security Policy Refinement: Extensible and Adaptive Network Enforcement for Evolving Security Contexts},
    pdfauthor={Davide Colaiacomo and Cataldo Basile},
    pdfsubject={IEEE Transactions on Dependable and Secure Computing},
    pdfkeywords={security policy refinement, network security, capability models, adaptive enforcement}
}

\AtBeginDocument{\lefthyphenmin=2\righthyphenmin=3}

\newcommand{\rotcell}[1]{%
    \makebox[0pt][l]{\hspace*{-5pt}\rotatebox{75}{\scriptsize #1}}%
}

\newcommand*\circled[1]{%
    \smash{\tikz[baseline=(char.base)]{
        \node[
            circle,
            draw,
            line width=0.4pt,
            inner sep=0pt,
            outer sep=0pt,
            minimum size=1.0em,
            font=\scriptsize
        ] (char) {#1};
    }}%
}

\DeclareRobustCommand{\cfull}{%
    \tikz[baseline=-0.55ex]\fill (0,0) circle (0.55ex);%
}

\DeclareRobustCommand{\chalf}{%
    \tikz[baseline=-0.55ex]{%
        \draw[line width=0.4pt] (0,0) circle (0.55ex);
        \fill (0,0) (0,0.55ex) arc (90:-90:0.55ex) -- cycle;
    }%
}

\DeclareRobustCommand{\cnone}{%
    \tikz[baseline=-0.55ex]\draw[line width=0.4pt] (0,0) circle (0.55ex);%
}

\newcommand{\cnr}{--}

\begin{document}
    \title{Knowledge-Driven Security Policy Refinement: Extensible and Adaptive Network Enforcement for Evolving Security Contexts}
    
    \author{Davide Colaiacomo \orcidlink{0009-0001-1761-5218} and Cataldo Basile \orcidlink{0000-0002-8016-1490}, \IEEEmembership{Member, IEEE}
        \thanks{The authors are with the Dipartimento di Automatica e Informatica, Politecnico di Torino, 10129 Torino, Italy (e-mail: cataldo.basile@polito.it; davide.colaiacomo@polito.it).
        \textbf{This manuscript has been submitted to IEEE Transactions on Dependable and Secure Computing (TDSC) for consideration in December 2026.}}
    }
    
    \maketitle
    
    \begin{abstract} 
        Security policy refinement translates high-level security intents into configuration rules.
        In large and heterogeneous networks, refinement must jointly determine how and where each intent can be enforced.
        As security requirements, available knowledge, and network conditions evolve, revising these decisions also requires managing previously deployed rules.
        We propose a knowledge-driven adaptive refinement approach that separates refinement logic from intent-interpretation knowledge and models of security control capabilities.
        By generating interpretation knowledge from evolving cyber threat intelligence, the approach supports new types of enforcement requirements without modifying the general refinement logic.
        It also tracks which requirements each deployed rule serves and where it is enforced, preserving necessary protections when enforcement changes.
        We validate the approach in an emulated enterprise-like network with heterogeneous security controls using KIRANE (Knowledge-driven Intent Refinement for Adaptive Network Enforcement), a prototype that derives enforcement requirements from threat intelligence.
        The results show correct enforcement of the evaluated prohibitions, support for additional requirement types through knowledge extensions, identification of unenforceable intents, consistent management of shared protections, and selective rule withdrawal after reallocation.
    \end{abstract}


    \section{Introduction}
    \label{sec:introduction}
    \IEEEPARstart{N}{etwork} security controls help organizations protect networked assets.
One approach to managing this protection is to express security requirements as high-level \textit{security intents}, without specifying the controls or configuration commands to enforce them~\cite{valenza2018PolicySpecification,han2012PolicyLanguages}.
Refining these intents into configuration rules raises three questions: \textit{where} enforcement should take place, \textit{which} security controls should perform it, and \textit{how} those controls should be configured~\cite{bandara2004PolicyRefinement,craven2010PolicyRefinementDecomposition}.

Enterprise networks comprise heterogeneous security controls distributed across multiple segments.
These controls differ in the traffic they can observe and the capabilities they provide.
A packet filter can restrict traffic based on IP addresses and TCP ports, while an HTTP filter can inspect information in web requests.
Suitable controls must observe the relevant attributes and support the required capabilities.
Moreover, traffic may follow several paths, requiring enforcement at multiple locations.
Incorrect placement or configuration can leave required protections unenforced or interfere with legitimate communication~\cite{wool2004FirewallErrors,alshaer2004FirewallPolicies,scarfone2009FirewallPolicy}.

After initial deployment, security intents, refinement knowledge, and network context may evolve.
Changes in network paths, available controls, or their capabilities may require reallocating enforcement even when intents remain the same~\cite{basile2019SecurityPolicyEnforcement,roblesenciso2025DynamicAllocation}.
Threats also evolve: \cti informs security engineers about potentially malicious infrastructure and behavior~\cite{wagner2016MISP,oasis2021STIX21}, for instance through \iocs such as IP addresses, domains, and URLs.
New \iocs may justify additional protections, while existing ones may lose relevance and no longer require enforcement~\cite{iklody2018DecayingIndicators}.
Threat information may also introduce different types of artifacts and combinations of contextual conditions.
Extending enforcement to these requirements should not require programming a new refinement procedure for each type of indicator or control.

Adaptation requires more than generating new rules.
Independent enforcement requirements may justify the same deployed rule: two independently managed \iocs may require blocking the same network artifact, and the rule must be retained while either still requires it.
Conversely, obsolete rules may unnecessarily restrict legitimate communication.
Network changes may also require installing rules at new locations and withdrawing obsolete ones.
The challenge is to maintain intent--enforcement relationships as refinement inputs evolve.

Existing approaches adapt enforcement when policies or the network change~\cite{basile2019SecurityPolicyEnforcement,bringhenti2025AttackMitigation,roblesenciso2025DynamicAllocation} and derive mitigations from \cti~\cite{settanni2023ThreatRemediation,basile2026SecurityControlsModel}.
Retention based on surviving references exists for shared \cti observables~\cite{ciscoThreatIntelligenceDirector} and for policy entries at a fixed location~\cite{ciliumPolicyMapOwnership}.
Rules produced by refinement differ, because their form and location depend on topology and control capabilities.
Tracking the enforcement requirements they serve is needed in two situations: an enforcement requirement is withdrawn while another still needs the same rule, and a reallocation changes the rules an enforcement requirement needs while its identity, and thus its later withdrawal, must be preserved.
Among the approaches compared in Section~\ref{sec:related}, none reports handling both.
This motivates our research question: \emph{How can security policy refinement derive enforcement from evolving knowledge, such as \cti, keep the complete matching predicates of independently managed enforcement requirements across heterogeneous controls without modifying the general refinement logic, and preserve still-required protections after withdrawal or reallocation?}

We propose a knowledge-driven adaptive refinement approach.
As in knowledge-based refinement~\cite{basile2019SecurityPolicyEnforcement,basile2026SecurityControlsModel}, we separate the general refinement logic from the knowledge and capability models that determine supported enforcement semantics.
Here, the knowledge used to interpret intents is generated from \cti and updated independently.
The approach also records, for each deployed rule, the independently managed enforcement requirements it serves and where it is enforced.
We implement the approach in \kirane (Knowledge-driven Intent Refinement for Adaptive Network Enforcement), a prototype for \cti-informed \emph{prohibition intents}, which specify network traffic that must be denied.
Given these intents, structured \cti and a network model, it selects suitable security controls, generates the required configuration rules and updates them selectively as \ioc actionability and network conditions change.

The main contributions of this paper are as follows.\\
\textbf{Knowledge-driven adaptive refinement model.}
We model refinement as a state-dependent process in which knowledge determines the enforcement requirements of each intent, and define owners, effective-rule identities that include the enforcement location, and deployment bindings.
These dependencies preserve the protections still needed when enforcement requirements are withdrawn, or enforcement is reallocated.\\
\textbf{Instantiation in \kirane.}
We apply the model to \cti-informed prohibitions: compound matching predicates are derived from knowledge generated from \cti and allocated over heterogeneous L3/L7 controls, so that new types of enforcement requirements can be supported without modifying the general refinement logic.
The conceptual foundation of knowledge-based refinement originates from~\cite{basile2019SecurityPolicyEnforcement}, while the security capability models are reused from~\cite{basile2026SecurityControlsModel}.\\
\textbf{Evaluation of enforcement and adaptation.}
We evaluate \kirane in an emulated enterprise-like network against predefined expected outcomes, covering heterogeneous prohibition types, support for additional enforcement requirements through generated knowledge, unsupported and infeasible intents, allocation quality, and adaptation to \cti and network changes.

\textit{Scope of claims.}
We claim the knowledge-driven derivation of compound matching predicates from \cti, its extension to new types of enforcement requirements through generated knowledge, the dependency model, and their use in refinement and adaptation.
Control capabilities are standardized knowledge from the capability model of~\cite{basile2026SecurityControlsModel}, which also provides the Converter and Translator; the conceptual premise of knowledge-based refinement originates from~\cite{basile2019SecurityPolicyEnforcement}, and refinement knowledge is generated from \cti by a system that extends~\cite{bonfanti2026ThreatFirewallRules}.
We do not evaluate the Converter or Translator; a reference generator produces native rules from intermediate rule specifications.
    
    \section{Background}
    \label{sec:background}
    This section introduces the foundations of security policy refinement, \cti-informed enforcement, and dependency management between security intents and deployed configurations.

\subsection{Policy refinement and enforcement allocation}
\label{background:problems}

Security policy refinement derives progressively more concrete policies from high-level intents~\cite{bandara2004PolicyRefinement,moffett1993PolicyHierarchies,bringhenti2024AutomationSurvey}.
In this work, refinement determines \textit{how} to express an intent in configuration rules, whereas enforcement allocation determines \textit{where} to enforce it.
These decisions are interdependent: intents determine the required capabilities, while available controls constrain how and where enforcement is possible~\cite{basile2019SecurityPolicyEnforcement,basile2026SecurityControlsModel}.

Network reachability depends on topology, forwarding behavior, and intermediate-device configuration~\cite{xie2005StaticReachability,kazemian2012HeaderSpaceAnalysis,basile2017ReachabilityAnalysis}.
Enforcement must cover the relevant paths with controls supporting the required matching conditions and action.
For example, blocking access to a domain through two distinct proxies may require restrictions at both.
Eligible controls must also be able to observe the relevant traffic attributes~\cite{paine2023IoCLifecycle}.
Inspecting encrypted request fields requires HTTP filters to access decrypted traffic, e.g., via TLS termination or interception~\cite{naylor2014CostOfS,durumeric2017HTTPSInterception}.

We adopt the following languages and models for refinement and enforcement allocation.
\hspl expresses security intents through a subject, action, and object, with optional parameters.
The \mspl expresses the conditions and actions of security policies independently of native configuration syntax~\cite{valenza2018PolicySpecification,basile2019SecurityPolicyEnforcement}.
The \scm describes security-control capabilities and provides mappings for translating \mspl policies into control-specific configurations~\cite{basile2026SecurityControlsModel}.
This separation lets \kirane support new types of enforcement requirements through generated knowledge, while the capability model remains external, stable knowledge about the controls.
\kirane uses \tosca, a language for representing typed components and their relationships~\cite{binz2014TOSCA}, to describe the network nodes, connectivity, and installed controls used for path reasoning.

\subsection{Cyber Threat Intelligence and IoC actionability}
\label{background:cti}

Structured \cti provides \iocs and contextual threat information to inform security restrictions~\cite{wagner2016MISP,oasis2021STIX21,ramsdale2020CTIFormats}.
Network-related \iocs may refer to IP addresses, domains, or URLs associated with suspicious activity.
We interpret each input intent independently using structured \cti entities.
Abandonment, remediation, or reassignment of malicious infrastructure may change an \ioc's relevance and warrant reassessment and eventual retirement~\cite{paine2023IoCLifecycle}.
Threat feeds have documented accuracy and coverage limitations~\cite{li2019ReadingTeaLeaves}.
STIX specifies \ioc validity periods and object revocation~\cite{oasis2021STIX21}, while MISP decay models estimate changing \ioc relevance~\cite{iklody2018DecayingIndicators}.
An actionability assessment evaluates available evidence against configured criteria to determine whether an \ioc still justifies enforcement.
Depending on these criteria, an \ioc may be deemed non-actionable even if the intelligence remains accurate and the associated threat persists.

\subsection{Persistent enforcement dependencies and provenance}
\label{background:provenance}

Independent enforcement requirements may need identical rules at the same node.
Removing a shared rule when one enforcement requirement ceases to apply can compromise enforcement still required by another.
Network changes may also require relocating enforcement even when intents remain unchanged.
Provenance describes the entities, actions, and agents involved in producing an artifact and their relationships~\cite{w3c2013PROVDM}.
Recording relationships between intents, rules, and installations preserves previous refinement and allocation decisions, supporting selective adaptation of deployed enforcement.

    \section{Adaptive Refinement Framework}
    \label{sec:design}
    Conventional policy refinement translates high-level security intents into enforceable configurations for given requirements and network conditions.
As security intents, refinement knowledge, and network context evolve after deployment, adaptive refinement must account for both current inputs and previous refinement decisions and enforcement dependencies.
The model characterizes refinement inputs, enforcement semantics, and persistent dependencies, independently of the refinement algorithms and enforcement technologies.
The notation fixes the meaning of terms that would be ambiguous in prose and defines the correctness criteria assessed in Sections~\ref{sec:rq1}--\ref{sec:rq2}; we do not derive formal properties from it.

We model adaptive refinement as a state-dependent process:
\begin{equation}
    \label{eq:adaptive-refinement}
    S'\in\mathrm{Ref}(I,C,N,S;\mathcal F,\mathcal G),
\end{equation}
where $I$ is the complete set of currently applicable security intents, $C$ is the contextual knowledge needed to determine what must be enforced for each intent, and $N$ describes the relevant network context, including topology, available security controls, and their capabilities.
The previous refinement state $S$ records information needed to maintain and evolve enforcement, while $S'$ is the resulting state.
Initial refinement is a special case in which no previous refinement state exists.
The process is parameterized by two strategies.
The allocation strategy $\mathcal F$ selects an enforcement solution among the admissible alternatives, potentially considering the previous state.
The policy composition strategy $\mathcal G$ specifies how interactions among security requirements are interpreted and resolved.
The design of allocation and conflict-resolution strategies is outside the scope of this work.

An admissible refinement must satisfy the admitted enforcement requirements of the feasible intents under the supplied knowledge and network context.
Rejected requirements and infeasible intents must be explicitly reported.
Hence, adaptive refinement has three correctness criteria:
\begin{enumerate}
    \item \emph{Semantic correctness:} the resulting enforcement satisfies the admitted enforcement requirements without introducing unintended permissions or restrictions beyond the accepted over-restriction for malicious indicators;
    \item \emph{Context-aware feasibility:} enforcement decisions are compatible with the available controls, their capabilities, and the relevant network constraints; if no admissible solution exists for an intent, refinement must report that intent as infeasible rather than produce partial enforcement of it;
    \item \emph{Adaptation correctness:} an accepted update must satisfy all admitted enforcement requirements of the feasible intents, including unaffected ones, and preserve the dependencies needed for subsequent refinement.
    A rejected update must not supersede the previous state.
\end{enumerate}
Criterion~1 is assessed by A1--A7 (target, near-match and unrelated traffic), Criterion~2 by B1--B3 and C1--C4, and Criterion~3 by E1 and E2.
These criteria concern completed refinement states.
They do not imply that intermediate deployment operations are atomic, that security properties hold throughout a configuration transition, or that adaptation minimizes configuration changes.
Such properties require additional mechanisms and guarantees.

The following subsections characterize the refinement inputs and admissible solutions, describe how allocation and policy composition interact, and define the state information required to preserve enforcement across successive executions.

\subsection{Refinement Inputs and Enforcement Semantics}
\label{sec:framework:inputs}

The refinement model distinguishes security intents, the knowledge used to interpret them, and the network context in which they must be enforced.
These inputs are conceptually independent of previous allocation decisions.

\emph{Security intents ($I$).}
The set $I$ contains all currently applicable security intents, including those unaffected by the latest update.
An intent specifies a required security behavior over a defined communication scope.
Refinement must account for the complete set rather than modified intents in isolation.

In this work, intents are expressed as high-level prohibition policies with a subject, deny action, and object.
An intent may refer to a set of subjects; resolving its members produces identifiable policy instances while preserving their originating intent and associated context.
Let $h=(s,\mathrm{deny},o)$ denote an applicable prohibition intent, whose subject $s$ may refer to a group.
Its subject and object identify the complete communication scope to which the restriction applies; they do not necessarily imply corresponding address-matching conditions in the generated rules.
We accept over-restriction for malicious indicators when a rule also denies traffic from hosts outside the intent's scope behind the same control, provided that the complete matching predicate is preserved.
Group expansion, when needed, is an internal refinement step and does not change the identity or scope of the original intent.

\emph{Refinement knowledge ($C$).}
The knowledge input provides contextual facts and the semantic knowledge needed to interpret security intents and derive enforcement predicates.
Separating this knowledge from the refinement procedure enables knowledge-driven extensibility without modifying the refinement engine.
Our solution assumes that this knowledge has already been processed for refinement; extracting and interpreting raw threat reports is outside its scope.

The knowledge $C$ determines what must be enforced for each intent.
We refer to each independently managed unit derived from $C$ as an enforcement requirement, with its own identity, applicability and provenance.
Let $Q(h, C)$ denote the set of enforcement requirements currently applicable to intent $h$.
For \cti-informed prohibitions, each enforcement requirement is a restriction that specifies the conditions under which traffic must be denied.
For an enforcement requirement $q\in Q(h, C)$, we express these conditions through a matching predicate $\phi_q(x)$, where $x$ is a traffic observation.
The predicate captures the matching conditions and their logical relationships, both of which enforcement must preserve.

For example, a destination IP \ioc qualified by a TCP port corresponds to a single enforcement requirement whose predicate matches only traffic satisfying both conditions.
Conversely, two independently actionable \iocs define distinct enforcement requirements, even if they ultimately produce identical enforcement rules.
Their identities must remain distinct because their applicability may evolve independently.
The applicability of enforcement requirements is determined from the processed knowledge $C$, including the outcome of any required actionability assessment.
Thus, $Q(h, C)$ may change as threat knowledge evolves, even if the refinement model does not specify how raw \cti observations are processed.

\emph{Network context ($N$).}
The network input describes the topology, relevant forwarding paths, available security controls, their capabilities, and the constraints affecting enforcement.
Capability models describe what each security control can enforce; they are external, standardized knowledge~\cite{basile2026SecurityControlsModel} and are not modified by refinement.
For a prohibition intent $h$, let $P(h, N)$ denote the set of communication paths admitted by the supplied network model for its entire communication scope, including all represented members of group-valued subjects or objects.
Each path identifies the network nodes traversed by traffic within that scope.

A prohibition must be enforced on every relevant path, but only through controls capable of implementing its complete matching predicate and denial action in the applicable traffic context.
Traversal alone does not establish suitability: a control must also provide the necessary matching capabilities, traffic visibility, and enforcement scope.
For instance, application-layer predicates cannot be allocated to controls that cannot observe the corresponding attributes.

The coverage requirements for an intent $h$ are therefore:
\begin{equation}
    \label{eq:requirements}
    R(h,C,N)=Q(h,C)\times P(h,N).
\end{equation}
Each pair $(q,p)$ is the coverage requirement to enforce $q$ along path $p$.
A single security control may satisfy multiple coverage requirements if it lies on the corresponding paths and supports their matching predicates and denial actions.
Otherwise, complete enforcement may require multiple controls.

A prohibition requires no additional enforcement if the network model establishes that communication is impossible within its scope.
Missing paths in an incomplete network model do not establish that communication is impossible.

\subsection{Feasibility and Enforcement Allocation}
\label{sec:framework:feasibility}

Refinement must determine which enforcement allocations can satisfy the coverage requirements.
We distinguish the admissibility of an allocation from the strategy used to select it.
Hence, the refinement process can use different allocation algorithms without changing the enforcement semantics.

\emph{Per-intent feasibility.}
Let $A(N)$ denote the set of available \pairs in the supplied network context.
For a prohibition intent $h$, a candidate $a\in A(N)$ is eligible for a coverage requirement $r=(q,p)\in R(h, C, N)$ if it lies on path $p$ and can enforce the complete predicate $\phi_q$.
Let $\Gamma(h, a)\subseteq R(h, C, N)$ denote the coverage requirements for which $a$ is eligible.
Eligibility accounts for the control's capabilities, traffic visibility, and placement constraints.
An allocation for $h$ determines which \pairs are selected for enforcement and which coverage requirements each selected pair must satisfy.
Let $X_h\subseteq A(N)$ denote the set of selected \pairs, and let $\Omega_h$ denote the assignments of coverage requirements to these pairs.
An allocation is complete only if every coverage requirement in $R(h, C, N)$ is assigned to at least one eligible pair and all assignments preserve the required enforcement semantics.

The set of complete admissible allocations for $h$ is $\varepsilon(h, C, N)$.
If $\varepsilon(h, C, N)=\varnothing$, the prohibition cannot be enforced under the supplied network context and supported enforcement semantics.
Threat information that fails knowledge validation is excluded before deriving enforcement requirements.
Infeasibility is determined per intent: a newly submitted infeasible intent is rejected without preventing the refinement of other feasible intents.
For an established intent whose scope and previously admitted predicates remain unchanged, newly introduced enforcement requirements without complete admissible coverage are reported and rejected independently.
Let $\widetilde C$ denote the knowledge remaining after this admission step, which depends on $C$, $N$, and $S$.
Allocation then uses the coverage requirements $R(h,\widetilde C, N)$.
Previously admitted requirements are not discarded to obtain a feasible allocation.

\emph{Global feasibility.}
Allocations that are admissible for individual intents may not be admissible when combined.
For example, two intents may prescribe conflicting actions for the same traffic~\cite{lupu1999PolicyConflicts}.
Their allocations may also compete for shared resources, as in resource-constrained virtualized network environments~\cite{moens2014VNFPPlacement}.
Refinement must therefore consider how the enforcement of different intents interacts.

Let $\mathcal G$ denote a policy composition strategy specifying the intended behavior when security policies interact.
For brevity, the following allocation expressions use $C$ to denote the knowledge after admission.
Let $\mathcal X (I, C, N; \mathcal G)$ denote the set of enforcement solutions that satisfy the composed policy semantics and respect the network constraints.

For compatible prohibition intents, each prohibition must be enforced without compromising the enforcement of the others.
A global solution thus combines complete per-intent allocations that respect shared enforcement constraints:
\begin{equation}
    \label{eq:local-global}
    \mathcal X(I,C,N;\mathcal G)\subseteq\prod_{h\in I_f}\varepsilon(h,C,N),
\end{equation}
where $I_f=\{h\in I:\varepsilon(h, C, N)\ne\varnothing\}$ is the set of feasible intents, and the product represents all combinations of complete per-intent allocations.
Each allocation concerns an entire intent, including any coverage requirements derived through group expansion.

More general composition strategies may prescribe precedence between conflicting policy decisions.
In these cases, admissibility depends on whether the combined enforcement realizes the behavior prescribed by $\mathcal G$.

The composition strategy is supplied to the framework rather than derived by refinement.
Established strategies include First Applicable, Deny Overrides and Permit Overrides~\cite{oasis2013XACML30}, as well as precedence based on specificity, recency or authority~\cite{hu2012FirewallPolicyAnomalies}.
Our framework does not design these strategies; instead, it considers whether their prescribed behavior can be realized using the available security controls.

\emph{Allocation selection.}
When $\mathcal X(I,C,N;\mathcal G)\ne\varnothing$, an allocation strategy $\mathcal F$ selects a globally admissible solution:
\begin{equation}
    \label{eq:selection}
    \begin{aligned}
        X'&=\mathcal F\bigl(\mathcal X(I,C,N;\mathcal G),S\bigr)\in\mathcal X(I,C,N;\mathcal G).
    \end{aligned}
\end{equation}

Here, $X'$ denotes the selected global allocation, including the assignments needed to establish enforcement dependencies.
The previous refinement state $S$ may inform the selection, for example by favoring previously deployed enforcement locations, but does not determine which solutions are semantically admissible.
If no globally admissible solution exists for the feasible intents, refinement reports infeasibility.

\emph{Instantiation in \kirane.}
The evaluated implementation supports compatible \cti-informed prohibition intents and uses a greedy set-cover strategy~\cite{chvatal1979GreedySetCover} to allocate enforcement.
For each intent, the algorithm identifies the eligible \pairs and the coverage requirements that each pair can satisfy.
It iteratively selects the pair that covers the most residual coverage requirements, assigns them to the selected pair, and repeats until all are covered or no eligible pair remains.
Ties are resolved by preferring coverage of more distinct paths, proximity to the source, occurrence on more modeled paths, and finally lexical identifiers.
The greedy strategy does not use $S$: the previous state is the starting point of adaptation, not an allocation criterion.

The implementation may process expanded group members separately, but their combined assignments must cover the coverage requirements of the original intent.
The strategy constructs complete per-intent allocations directly, without enumerating $\varepsilon(h, C, N)$.
The greedy strategy provides a concrete instantiation of $\mathcal F$; solutions for policy conflicts and developing or optimizing allocation algorithms are outside the scope of this work.
The selected assignments provide the basis for deriving effective enforcement rules and recording their relationships with the originating enforcement requirements, as described next.

\subsection{Refinement State and Adaptation}
\label{sec:framework:state}

An admissible allocation identifies how the current security requirements can be enforced, but does not describe how enforcement should evolve from a previously established configuration.
Adaptive refinement therefore maintains a persistent state $S$ containing the information needed to relate successive refinement decisions, preserve enforcement dependencies, and identify the changes required by a new solution.

At a completed refinement step $t$, the state records the selected allocation and its assignments, the relationships between enforcement requirements and their effective rules, and the information needed to identify previously established configurations.
These relationships must be reconsidered whenever the applicable intents, refinement knowledge, or network context change.

\emph{Effective rules and ownership.}
Let $X_t$ denote the global allocation selected at step $t$.
The corresponding assignments determine which effective rules are required at each selected \pair.
Each effective rule is identified by a canonical identity $k$, derived from its enforcement target, matching semantics, action, and other parameters that affect enforcement behavior.
Identities are compared syntactically: overlap and subsumption between predicates, such as a domain and one of its URLs or nested address ranges, are not exploited.
This identity is independent of the enforcement requirement that needs the rule.
Consequently, distinct enforcement requirements that produce the same effective rule may share it while remaining independently identifiable.
To manage shared rules, refinement must retain the identity of each enforcement requirement that needs them.
For the supported intents, we refer to the identity of an enforcement requirement within its originating policy instance and \cti context as an owner $u$; we write $u_q$ for the owner of $q$, and $\kappa(q, a)$ for the identity $k$ of the rule that enforces $q$ at pair $a$.
Let $U_t$ denote the set of owners currently requiring enforcement, including those unaffected by the latest update.
The mapping $\Lambda_t(u)$ associates each owner with the effective-rule identities required to satisfy its enforcement requirement at step $t$.
These relationships may change over time: an enforcement requirement may remain applicable but require different rules after reallocation.

The owners of an effective rule $k$ and the desired set of effective rules are therefore:
\begin{equation}
    \label{eq:owners}
    \begin{aligned}
        O_t(k)&=\{u\in U_t:k\in\Lambda_t(u)\},\\
        E_t&=\{k:O_t(k)\ne\varnothing\}.
    \end{aligned}
\end{equation}
A rule is required as long as at least one active owner depends on it.
Its ownership may change without changing its effective identity or requiring a configuration update.

\emph{Ownership motivation.}
Recomputing $E_t$ and comparing it with $E_{t-1}$ would also retain shared rules, but it would re-run allocation at every withdrawal and could relocate the rules of unaffected enforcement requirements.
With ownership, a withdrawal never triggers reallocation: it removes only the dependencies of its owners and the rules left without owners, so the rules of other enforcement requirements do not move (E1, L5--L6), although the remaining allocation may no longer be minimal.
Because $k$ includes the enforcement location, a reallocation changes the rules an owner needs while its identity persists, so later withdrawals target the new location (E2.2).
Unlike owner-aware entries at a fixed location~\cite{ciliumPolicyMapOwnership}, ownership here follows reallocation.

\emph{State evolution.}
Given updated inputs $I_t, C_t, N_t$, adaptive refinement determines a globally admissible allocation using the supplied strategies $\mathcal F$ and $\mathcal G$, while also considering the previous state $S_{t-1}$.
$S_{t-1}$ is used to (i) reuse previously computed refinement knowledge and communication paths, (ii) identify retained effective rules, which require no configuration operation, (iii) map owners to existing deployment bindings, so that removals target the current location, (iv) apply withdrawals by updating ownership only, and (v) keep actionability counters.
The selected allocation determines the updated owner-to-rule relationships and desired enforcement state.
The changes in effective-rule membership are:
\begin{equation}
    \label{eq:rule-delta}
    \begin{aligned}
        \mathrm{Add}_t &= E_t\setminus E_{t-1},\\
        \mathrm{Remove}_t &= E_{t-1}\setminus E_t,\\
        \mathrm{Retain}_t &= E_t\cap E_{t-1}.
    \end{aligned}
\end{equation}
These differences describe the required changes in logical enforcement, not the successful execution of deployment operations.
In particular, retained rules whose owner sets change require an update to their dependency records, even when no native configuration operation is necessary.
For example, two independent enforcement requirements may need the same domain restriction at a proxy.
Their allocations may produce one effective rule with two owners.
If one enforcement requirement no longer applies, its ownership relationship is removed, but the rule remains necessary for the other.
Conversely, network changes may require enforcement at another proxy, giving the same active enforcement requirements new rule dependencies.

An instance-specific revalidation policy $\rho$ determines whether \cti-derived enforcement requirements remain actionable before they enter $Q(h, C)$.
In the evaluated implementation, let $a_t(i)=\operatorname{Eval}(\xi_t(i),\rho)\in\{0,1\}$ denote an actionability decision for \ioc $i$, based on supplied evidence $\xi_t(i)$ and the revalidation policy $\rho$.

Its counter $n_t(i)$ resets to $0$ when $i$ is evaluated as actionable, increments when it is evaluated as non-actionable, and remains unchanged when $i$ is not evaluated.
Withdrawal becomes eligible when $n_t(i)\ge\tau$, with configurable threshold $\tau\ge1$.
The processed knowledge $C$ thus incorporates the results of successive \cti assessments.
Independently managed \iocs retain distinct provenance even when their effective rules coincide.

\emph{Adaptation correctness.}
For a successfully established state, removing or changing an individual enforcement requirement must not invalidate enforcement still needed by other applicable ones.
More generally, an accepted update must account for all admitted enforcement requirements, not only those affected by the latest change.
A network-context change may leave a coverage requirement of an established intent without an eligible pair.
In this case, \kirane reports infeasibility and rejects the update without superseding the previous refinement state or withdrawing its enforcement.
The retained state does not establish complete coverage under the updated network context.
The same feasibility check can be applied to a planned network model before activating the change.
Algorithm~\ref{alg:refinement} summarizes a refinement step of \kirane.
The algorithm describes logical refinement; deployment bindings and verification of the resulting configuration operations are addressed in Section~\ref{sec:framework:deployment}.

\begin{algorithm}[t]
    \caption{Logical refinement step $t$ of \kirane (greedy instantiation of $\mathcal F$ for compatible prohibitions)}
    \label{alg:refinement}
    \footnotesize
    \begin{algorithmic}[1]
        \Require $I_t$, $C_t$, $N_t$, $S_{t-1}$
        \Ensure Updated desired state or rejection
        \State Initialize $U_t,\Lambda_t$ from $S_{t-1}$ (empty at initialization)
        \For{each intent $h\in I_t$ to be refined}
            \State Determine $\widetilde C_t$ by requirement admission
            \State $R\gets R(h,\widetilde C_t,N_t)$;\; $\Omega_h\gets\varnothing$
            \If{some $r\in R$ has no eligible pair}
                \State Report $h$ as infeasible
                \If{$h$ was previously established}
                    \State \Return rejection; retain $S_{t-1}$
                \EndIf
                \State \textbf{continue}
            \EndIf
            \While{$R\ne\varnothing$}
                \State $a^\ast\gets\arg\max_{a\in A(N_t)}|\Gamma(h,a)\cap R|$
                \State $\Omega_h\gets\Omega_h\cup\{(r,a^\ast):r\in\Gamma(h,a^\ast)\cap R\}$
                \State $R\gets R\setminus\Gamma(h,a^\ast)$
            \EndWhile
            \State Replace the previous owner mappings of $h$
            \For{each $q\in Q(h,\widetilde C_t)$ with assigned rules}
                \State $U_t\gets U_t\cup\{u_q\}$
                \State $\Lambda_t(u_q)\gets\{\kappa(q,a):((q,p),a)\in\Omega_h\}$
            \EndFor
        \EndFor
        \If{all submitted intents have been rejected}
            \State \Return rejection; retain $S_{t-1}$
        \EndIf
        \For{each withdrawn enforcement requirement $q$}
            \State Remove $u_q$ from $U_t$ and $\Lambda_t$
        \EndFor
        \State Compute $O_t$, $E_t$ (Eq.~\ref{eq:owners}) and $\mathrm{Add}_t$, $\mathrm{Remove}_t$, $\mathrm{Retain}_t$ (Eq.~\ref{eq:rule-delta})
        \State \Return updated desired state and required rule changes
    \end{algorithmic}
\end{algorithm}

\subsection{Deployment Consistency and Verification}
\label{sec:framework:deployment}

The refinement process determines an admissible allocation and the effective rules required to implement it.
However, the correctness of these logical decisions does not establish that the corresponding configurations have been successfully generated and deployed.
Adaptive refinement must therefore distinguish the desired enforcement state from the enforcement actually established on the target security controls.

\emph{Deployment bindings and provenance.}
Each effective-rule identity $k$ identifies a required enforcement behavior at a specific \pair, independently of the enforcement requirements that justify it.
A deployment binding $\beta_t(k)$ associates that identity with its target control and an identifiable configuration unit.
Depending on the control, this unit may consist of a single rule or a collection of directives to be managed together.
The binding allows refinement decisions to be related to existing installations.
When a rule remains necessary despite a change in its ownership, the same configuration is retained.
When its final owner ceases to require it, the binding identifies the configuration unit to be withdrawn.
Bindings and their associated deployment operations are retained as provenance records after the related configurations have been removed.
In PROV-DM terms~\cite{w3c2013PROVDM}, \iocs, enforcement requirements, effective rules and configuration units are entities, refinement steps and deployment operations are activities, and \kirane and \cti sources are agents; a rule \textit{wasDerivedFrom} its enforcement requirements, and a configuration unit \textit{wasGeneratedBy} its installation and \textit{wasInvalidatedBy} its removal.
For example, the records link the L4 Edge Firewall rule to SRC-A and SRC-B.

\emph{Desired and observed enforcement.}
Let $E_t$ be the desired effective-rule set obtained from the current allocation and ownership relationships, as defined in Section~\ref{sec:framework:state}.
Let $D_t$ denote the set of managed effective-rule identities whose corresponding native configuration units have been established through inspection at a completed verification step.
The condition $D_t=E_t$ expresses consistency between the desired and observed managed enforcement state.
For an effective rule implemented through multiple native directives, verification must establish the presence and correctness of the complete managed unit, including any ordering or other parameters affecting its behavior.
This equality concerns the managed configurations but does not, by itself, establish the semantic correctness of their traffic-processing behavior, which is a separate network verification problem~\cite{li2019NetworkVerificationTesting}.
That requires verifying that the generated rules preserve the derived matching predicates, required actions, and communication scopes subject to the accepted over-restriction, accounting for control capabilities and network behavior.

\emph{Deployment outcomes and adaptation.}
The logical differences between successive desired states are executed and verified separately: acknowledgment is not evidence of enforcement, and adaptation applies only to verified deployments (Section~\ref{sec:impl:tracking}).
In the evaluated implementation, configuration inspection verifies the presence and structure of the required native rules, while traffic observations assess the intended restrictions and the preservation of unaffected initial behavior.
    
    \section{Implementation}
    \label{sec:implementation}
\begin{figure*}[!t]
    \centering
    \includegraphics[width=\linewidth]{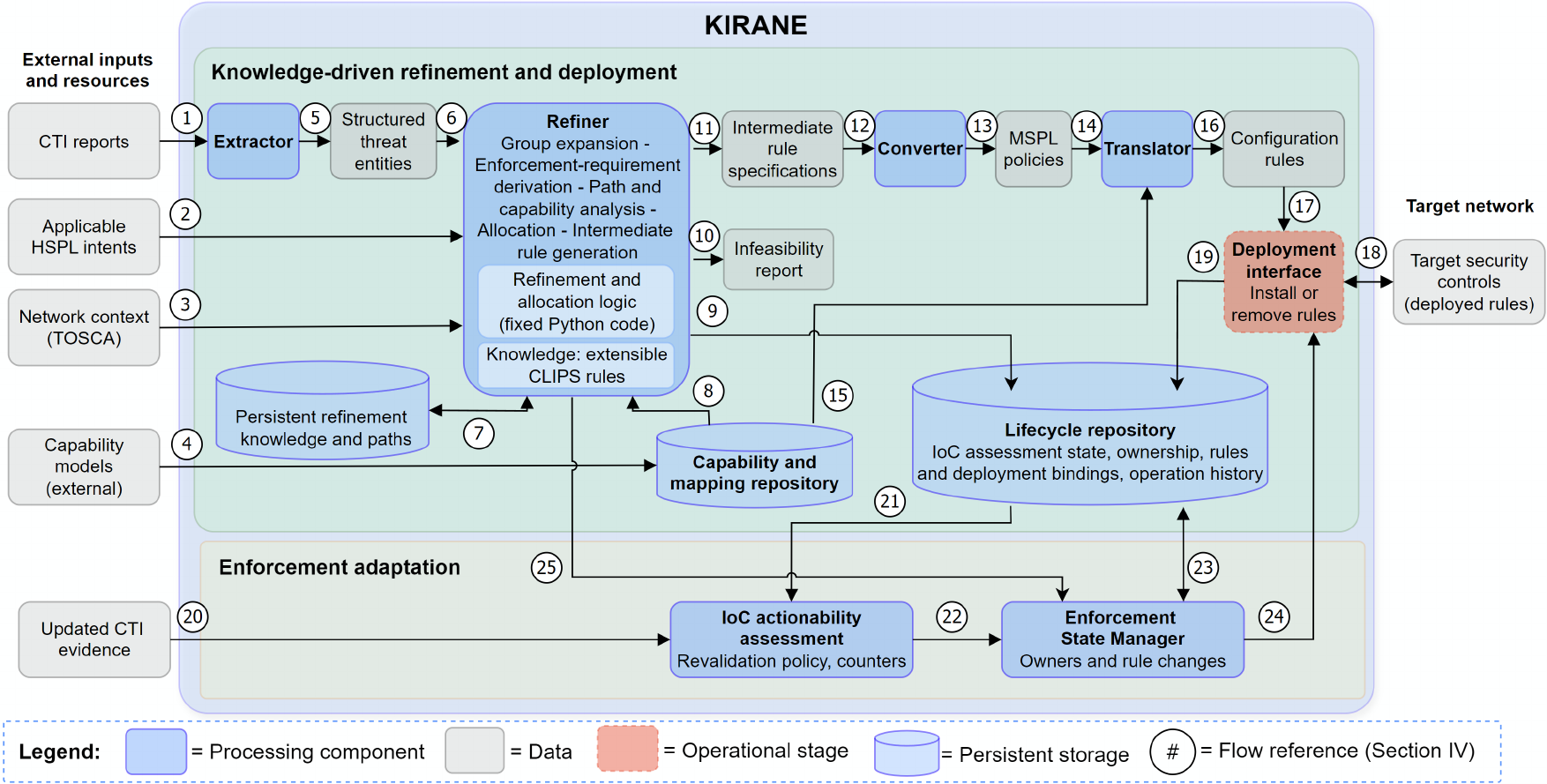}
    \caption{\kirane architecture: knowledge-driven refinement, deployment and adaptation through persistent enforcement dependencies.}
    \label{fig:architecture}
\end{figure*}

    \kirane instantiates the adaptive refinement model introduced in Section~\ref{sec:design} for \cti-informed prohibition intents.
It is implemented in Python and uses \clips, a rule-based expert system tool that derives new facts by applying rules to a knowledge base~\cite{wygant1989CLIPS}.
Figure~\ref{fig:architecture} shows the refinement and deployment components and how they use persistent enforcement records to support adaptation.

\subsection{Forward refinement and deployment}

The architecture includes an upstream Extractor that processes \cti reports~\circled{1} into structured threat entities~\circled{5}, building on our earlier work~\cite{bonfanti2026ThreatFirewallRules}.
The Refiner receives these entities~\circled{6}, the \hspl prohibition intents that refer to them~\circled{2}, and a \tosca model of the target network~\circled{3}.
Extraction from raw reports, intent authoring, and the association of intents with threat entities are outside the scope of the evaluation.

The supplied security-capability models describe the capabilities of the available security controls and are stored in a repository~\circled{4}.
The Refiner consults this repository~\circled{8} to determine which controls can enforce the restrictions specified by each intent.
The Refiner is knowledge-driven: its general refinement logic is separate from the knowledge used to interpret security intents and determine their enforcement requirements.
This knowledge comprises contextual facts, \clips inference rules, and security capability models.
Refinement knowledge derived from \cti builds on~\cite{bonfanti2026ThreatFirewallRules}, while security capability models are provided by~\cite{basile2026SecurityControlsModel}.
Support for new types of enforcement requirements can be introduced by extending the inference rules and, where necessary, the capability models, without modifying the general refinement logic.
The latter processes the derived matching predicates, allocates enforcement across relevant paths, generates intermediate rule specifications, reports infeasibility, and maintains enforcement as its inputs change.
Knowledge that fails validation is discarded before refinement.
The Refiner stores refinement knowledge and the communication paths obtained from the network model for reuse in subsequent refinement iterations~\circled{7}.

The Refiner expands group-valued subjects, derives enforcement requirements and identifies the communication paths on which each must be enforced.
It then applies the greedy set-cover strategy to select eligible \pairs and determine which enforcement requirements each pair must enforce along the relevant paths.
If, after requirement admission, no eligible pair can satisfy a coverage requirement of an intent, the Refiner reports the intent as infeasible, with the reason~\circled{10}.

Before proceeding, the Refiner checks that each \ioc is correctly associated with its qualifying conditions and that all coverage requirements have been assigned.
The Refiner uses these assignments to generate intermediate rule specifications~\circled{11}, which include the selected enforcement target, all matching conditions, and the denial action.

The Converter receives these specifications~\circled{12} and expresses them as \mspl policies~\circled{13}.
The Translator receives such policies~\circled{14} and uses the \scm mappings stored in the security-capability repository~\circled{15} to generate the configuration rules for the selected controls~\circled{16}~\cite{basile2026SecurityControlsModel}.
The repository is therefore used both to identify suitable controls and to generate their configurations.
The implementation supports heterogeneous enforcement using iptables, Squid, and ModSecurity.
The generated rules are sent to the deployment interface~\circled{17}, which deploys them on the target network~\circled{18}.

\subsection{Enforcement adaptation}

During rule generation, the Refiner records in the persistent lifecycle repository~\circled{9} which rules each enforcement requirement needs.
The lifecycle repository also receives deployment bindings and configuration operation information from the deployment interface~\circled{19}.
These records identify where a rule has been installed and which enforcement requirements still need it.

When new \cti evidence becomes available~\circled{20}, the assessment component retrieves the previously recorded indicator state~\circled{21} and evaluates the \iocs according to the configured revalidation policy.
The component uses the assessment results and the retirement threshold to determine which enforcement requirements should be withdrawn.
The resulting decisions are sent to the Enforcement State Manager~\circled{22}.

The Enforcement State Manager retrieves the ownership and deployment records from the lifecycle repository~\circled{23}.
It updates the owners of the effective rules according to the assessment results, preserving those unaffected by the update.
By comparing the rules required before and after the update, the Enforcement State Manager determines which rules must be added, removed, or retained.
If only the owners of a retained rule change, the repository is updated without modifying the installed configuration.
The required configuration operations are sent to the deployment interface~\circled{24}.
When the network context changes, the Refiner processes the updated model and derives new allocations, intermediate rule specifications and ownership relationships.
The Enforcement State Manager receives the resulting desired state~\circled{25} and compares it with the previously recorded state to determine the required configuration changes.
The updated ownership and deployment records support subsequent actionability-driven updates, as evaluated in Section~\ref{sec:rq2}.

In the evaluated implementation, the revalidation policy $\rho$ considers an \ioc non-actionable if it is explicitly absent from the latest feed, its \textit{to\_ids} attribute is false, it is marked as decayed, or its \textit{valid\_until} timestamp precedes the evaluation time.
Any of these conditions produces $a_t(i)=0$.
These conditions reflect the configured assessment criteria rather than the \iocs' intrinsic properties.
An enforcement requirement becomes eligible for withdrawal after $\tau$ successive non-actionable evaluations.
The threshold counts evaluations rather than independent observations; successive evaluations may use unchanged evidence.
The lifecycle experiments use $\tau=2$.

\subsection{Deployment and operation tracking}
\label{sec:impl:tracking}

The deployment interface installs rules generated during forward refinement and applies changes requested by the Enforcement State Manager.
For each effective rule, it records a deployment binding containing its identity, target \pair, and a unique marker for the corresponding configuration at that pair.
The marker remains unchanged when owners change and allows subsequent operations to locate the installed configuration.
Bindings are retained after rule removal to preserve installation history.

Each configuration operation specifies the effective rule, target device, and action.
Initially marked as \textit{planned}, it becomes \textit{submitted} when a job is issued to the target device.
Upon acknowledgment, the deployment interface marks the operation as \textit{executed} or \textit{failed} based on the reported outcome.
An executed operation becomes \textit{verified} when configuration inspection confirms the rule's presence after addition or its absence after removal.

Ownership information, deployment bindings, and operation records are saved in a persistent snapshot, allowing the retrieval of information about previously established enforcement.
The evaluated adaptation workflow assumes that the preceding deployment was completed and verified.

The reported deployment results cover only runs in which all required configurations were generated, installed, and verified; transitions and recovery are discussed in Section~\ref{sec:discussion}.
    
    \section{Experimental Design}
    \label{sec:methods}
    The overarching research question introduced in Section~\ref{sec:introduction} concerns both the initial enforcement of security intents and adapting deployed enforcement as the security context changes.
We investigate both through two research questions:
\begin{itemize}
    \item \textbf{RQ1 -- Extensible refinement across heterogeneous network contexts.}
    Can \kirane derive enforcement that preserves the complete matching predicate of each enforcement requirement across heterogeneous controls and network contexts, and support a new type of enforcement requirement through generated knowledge, without modifying the general refinement logic?
    \item \textbf{RQ2 -- Adaptive refinement.}
    Can \kirane adapt deployed enforcement to \cti updates and network changes while preserving the protections still needed by other enforcement requirements?
\end{itemize}

The experiments use controlled inputs, fixed implementation snapshots, and a predefined oracle for the generated rules, enforcement locations, and traffic decisions.

\subsection{Emulated Network and Initial State}

The experiments use an enterprise-like network emulated with Kathar\'a, a container-based network emulation framework.
The reference laboratory contains 31 devices and 31 collision domains, including external services, enterprise endpoints, routing devices, security controls, and management nodes.
Public services are separated from headquarters, branch, and data-center segments.
Perimeter and internal firewalls provide packet filtering; a ModSecurity Web Application Firewall (WAF) protects inbound web traffic; and separate Squid proxies control headquarters and branch HTTP egress.
A private Wide Area Network (WAN) and dual core routers provide alternative communication paths.
Selected experiments vary the reference topology, forwarding paths, and control eligibility.

Before deploying any \cti-derived rules, the network operates with its existing routing and security configurations, which define the initial network state.
We record representative permitted and prohibited traffic decisions and the corresponding security configurations.
These records help verify the effects of CTI-derived rule deployment, adaptation, and withdrawal.

The validation material, including the Kathar\'a topology, device configurations, experimental inputs, expected outcomes, recorded observations, and allocation benchmark scripts, is available at \url{https://github.com/DaveC0la/KIRANE-validation}.

\subsection{Experimental Campaigns}

RQ1 examines enforcement of supported prohibition types across different network contexts and identifies unsupported or infeasible intents.
We also evaluate knowledge-driven extensibility by introducing support for a new type of enforcement requirement through generated knowledge, without modifying the general refinement logic.
A separate benchmark compares greedy allocation with an \ilp reference on instances from the network-context experiments and on synthetic multipath instances designed to assess optimality.

RQ2 evaluates successive updates to established enforcement while retaining ownership and deployment records.
E1 examines actionability-driven adaptation to \cti updates, including new restrictions, rule sharing between independent enforcement requirements, selective and final-owner withdrawal, and both withdrawal orders.
E2 evaluates adaptation to network-context changes while intents remain applicable, considering an additional enforcement point, a forwarding-path change, and loss of control eligibility.
The experiments examine repeated refinement and unchanged desired-state processing, and verify subsequent withdrawal using updated deployment bindings.
The forwarding-path scenario also examines actionability-driven withdrawal after reallocation and complements physical verification with logical evaluation of both withdrawal orders for a shared migrated rule.
Complementary refinement experiments examine intent removal and restoration, admission of new enforcement requirements, and rejection of infeasible network-context updates.

\subsection{Verification and Measurements}

Before running the experiments, two security experts specified the expected outcomes.
They formalized them as an oracle: for each case, the required matching conditions and denial action, the admissible enforcement locations, the expected traffic decisions and, after each update, the expected rules, owners and bindings.
We are not aware of a tool that accepts the same inputs (compound predicates derived from \cti, heterogeneous L3/L7 controls and ownership of enforcement requirements), and comparing against re-implementations would measure the re-implementation rather than the original work; for network-context and intent changes, cold refinement serves as the reference for the desired state.
For unsupported or infeasible intents, we verify that refinement reports failure rather than producing incomplete or incorrect solutions.
For the complementary refinement-only experiments, verification concerns the reported rejection outcomes, intermediate rule specifications, ownership relationships, and persistent refinement state rather than physical configuration changes.

The experiments exercise the Refiner and the ownership and deployment-management mechanisms of \kirane.
In the deployment tests, the reference generator produces native rules from the intermediate rule specifications in place of the Converter and Translator~\cite{basile2026SecurityControlsModel}, which are outside the scope of our claims (Section~\ref{sec:introduction}).
The validation harness coordinates component execution, configuration operations, state persistence, and independent verification.
Generated deny rules are integrated into the initial configurations according to the rule evaluation semantics of each security control.
During reallocation, replacement rules are installed before superseded rules are removed, with forwarding changes coordinated accordingly.
All evaluated scenarios satisfied their expected outcomes.
The laboratory configuration prevents outbound HTTP traffic from bypassing the proxies.
Actionability evaluations were triggered by scripts at each lifecycle state; an \ioc that becomes actionable again after withdrawal is enforced again only after a subsequent monitored change.
The application-layer experiments use HTTP traffic, with ModSecurity inspecting inbound requests at the reverse proxy and Squid inspecting outbound requests at the forward proxies.
The evaluated request attributes are therefore directly visible to the selected controls.
Target traffic tests assess whether the intended prohibitions are enforced, while near-match and unrelated traffic tests verify that other tested traffic decisions remain unaffected.
Configuration snapshots, counters, logs and packet captures provide complementary evidence.
After withdrawing the rules, we verify the restoration of initial security configurations and traffic decisions.

After each update, we compare effective rule identities, owners, deployment bindings and configuration operations with the expected state, verifying additions, removals and retention rather than merely comparing rule counts.
We examine whether ownership changes or repeated processing of unchanged desired states cause unnecessary configuration operations.
For network-context changes, we also compare refinement with retained knowledge against cold refinement, i.e., refinement from scratch under the updated model.
We verify that the updated placement requirements are satisfied, superseded rules are removed, and configurations, ownership, and deployment provenance are consistent.
Traffic tests verify enforcement of applicable prohibitions and preservation of unrelated traffic decisions after each adaptation.

For allocation quality, we compare the number of pairs selected by the greedy procedure with the minimum number obtained using an ILP reference.
Both procedures use the same candidates and coverage requirements.
The benchmark uses five instances from the network-context experiments and three synthetic multipath instances to assess optimality.

Measurements were performed on a PC with an AMD Ryzen 7 5825U processor and 16 GB of RAM.
After one warm-up, each procedure was timed over 25 repetitions using \textit{time.perf\_counter\_ns}.
We report the median and 95th percentile, using the lower quantile convention for the latter.
ILP timings include problem construction and solver execution using PuLP 3.3.2 with CBC.
The timings cover only offline allocation and exclude refinement preprocessing, configuration generation, deployment, and verification.
    
    \section{RQ1: Enforcement across Supported Contexts}
    \label{sec:rq1}
    To answer RQ1, we evaluate enforcement correctness, preservation of initial traffic decisions, context-aware allocation, and the rejection of unsupported or infeasible intents.
We compare the allocation quality and computation time of the greedy strategy with those of an exact \ilp reference.
We also examine how support for new enforcement requirements can be introduced through knowledge extensions without modifying the general refinement logic.

\subsection{Enforcement of Supported Prohibitions}

Table~\ref{tab:semantic} summarizes seven prohibition cases across different security controls.
In all cases, the generated configurations and observed traffic decisions match the oracle.

\begin{table*}[t]
    \centering\small
    \caption{Enforcement of supported prohibitions.}
    \label{tab:semantic}
    \begin{tabularx}{\textwidth}{@{}lp{0.23\textwidth}p{0.21\textwidth}X@{}}
        \toprule
        Case & Tested enforcement requirement & Enforcement & Traffic observations \\
        \midrule
        A1 & Inbound malicious source IP & Edge Firewall / iptables & Access to the protected web service denied for the flagged source; unrelated traffic preserved; initial state restored after withdrawal \\
        A2 & Destination IP and TCP port & Corporate Firewall / iptables & Traffic matching both conditions denied; traffic matching only one condition remains allowed \\
        A3 & Inbound URL path & WAF / ModSecurity & Target path, including query-bearing requests, denied with HTTP 403; near-match request retains its initial HTTP 404 response \\
        A4 & Outbound host-qualified HTTP URL & HQ and branch / Squid & Target URL denied at both proxies; the same path at another host and unrelated URLs retain their initial decisions \\
        A5 & Inbound User-Agent containment & WAF / ModSecurity & Exact and embedded occurrences denied; benign and near-match strings allowed \\
        A6 & Outbound User-Agent containment & HQ and branch / Squid & Matching requests denied across five endpoint groups with extended refinement knowledge and the corresponding reference-generator mapping; benign and near-match requests remain allowed \\
        A7 & Domain apex and subdomains & HQ and branch / Squid & Domain and subdomains denied; unrelated domains and direct IP access remain allowed; domain access restored after withdrawal \\
        \bottomrule
    \end{tabularx}
\end{table*}

Cases A1 and A2 evaluate restrictions on newly initiated connections at packet filters.
A2 confirms that refinement preserves the conjunction of a destination IP address and TCP port: neither condition alone triggers denial.
Cases A3 and A5 evaluate application-layer restrictions at the WAF.
The source in these intents represents external traffic reaching the protected web service rather than a specific source IP address.
Matching requests from different external hosts are denied; near-match requests retain initial behavior.
Cases A4, A6 and A7 evaluate outbound HTTP restrictions at the headquarters and branch proxies.
A4 verifies that URL matching preserves the association between the host and path.
A6 extends outbound HTTP enforcement to User-Agent containment at the Squid proxies.
The Refiner processes the User-Agent-specific inference rules and capability information supplied as knowledge without modifying its general refinement logic.
The reference generator, which stands in for the Translator, provides the corresponding Squid mapping.
The evaluated rules treat spaces and horizontal tabs as equivalent at corresponding indicator positions.
In A7, expanding the group-valued intent produces five processing instances but requires only two effective rules, one at each proxy.

\subsection{Refinement under Different Network Contexts}

Table~\ref{tab:network-changes} presents three experiments that vary the network context while keeping the prohibition and refinement procedure unchanged.
Each context is refined separately.

\begin{table}[t]
    \centering\small
    \caption{Network-context variations.}
    \label{tab:network-changes}
    \begin{tabularx}{\columnwidth}{@{}lp{0.43\columnwidth}X@{}}
        \toprule
        Case & Network-context change & Selected enforcement \\
        \midrule
        B1 & Introduce an additional firewall on the traffic path & New Access Firewall \\
        B2 & Change the modeled forwarding path & Edge Firewall $\rightarrow$ Branch Firewall \\
        B3 & Exclude the Guest Firewall from new-rule allocation & Guest Firewall $\rightarrow$ Edge Firewall \\
        \bottomrule
    \end{tabularx}
\end{table}

B1 demonstrates allocation using an additional enforcement point.
B2 verifies allocation after a forwarding-path change.
B3 verifies the effect of management constraints independently of connectivity: the Guest Firewall remains operational but becomes ineligible for new-rule allocation.
Configuration inspections, packet traces and traffic probes confirm that the intended prohibitions are enforced while preserving the tested initial traffic decisions.
Rule withdrawal restores the corresponding initial configurations and traffic decisions.
RQ2 examines these transitions with enforcement already deployed.

\subsection{Unsupported and Infeasible Intents}

Table~\ref{tab:negative-cases} summarizes three cases in which a prohibition cannot be enforced.
Each case includes a feasible reference intent that can be refined under the corresponding conditions.

\begin{table}[t]
    \centering\small
    \caption{Unsupported and infeasible enforcement cases.}
    \label{tab:negative-cases}
    \begin{tabularx}{\columnwidth}{@{}lp{0.49\columnwidth}X@{}}
        \toprule
        Case & Tested condition & Observed outcome \\
        \midrule
        C1 & Unsupported temporal condition & Intent rejected \\
        C2 & No eligible control supports all required conditions together & Infeasible allocation \\
        C3 & Control supports the required conditions but is outside the traffic path & Infeasible allocation \\
        \bottomrule
    \end{tabularx}
\end{table}

C1 tests the rejection of unsupported conditions.
Complementing A2, C2 verifies that refinement rejects prohibitions whose individual conditions are supported but whose conjunction cannot be enforced at any eligible control.
C3 verifies that capability support alone is insufficient when the control is outside the relevant traffic path.
In all three cases, \kirane reports failure without generating incomplete rules for deployment.
The feasible reference intents are successfully refined in separate executions.
A complementary case (C4) combines the feasible and infeasible intents of C2 in the same execution.
Only the infeasible intent is rejected, while the generated rules, enforcement locations, and ownership relationships match those of the feasible reference execution.
These results validate the feasibility criterion (Section~\ref{sec:framework:feasibility}).

\subsection{Allocation Quality}

We assess the greedy allocation strategy by comparing the number of selected \pairs with the minimum number needed to satisfy the same coverage requirements.
Let $x_a\in\{0,1\}$ indicate whether candidate $a$ is selected.
The \ilp reference minimizes the number of selected pairs while ensuring that every coverage requirement is covered:
\begin{equation}
\label{eq:ilp}
    \begin{aligned}
        \min \sum_{a\in A(N)}x_a \quad \text{s.t.} \sum_{\substack{a\in A(N):\\ r\in\Gamma(h,a)}}x_a\geq1, \forall r\in R(h,C,N).
    \end{aligned}
\end{equation}
Both methods use the same candidates and coverage requirements.
The five instances derived from the network-context experiments use the candidate coverage information recorded during refinement.
In Table~\ref{tab:allocation_quality}, Paths counts the paths of one processing instance, Cand.\ the candidate pairs, and T0/T1 denote the configurations before and after the change.
The B1 instance includes three firewalls and a Squid proxy among the model-level candidates.
The three synthetic multipath instances AS1--AS3 are designed to assess optimality: they specify candidate coverage directly, with overlaps that can lead the greedy strategy to select more pairs than necessary.
Table~\ref{tab:allocation_quality} reports allocation sizes and computation times.

\begin{table}[t]
    \centering
    \footnotesize
    \caption{Greedy and ILP allocation: selected pairs and computation time (median/95th percentile over 25 runs).}
    \label{tab:allocation_quality}
    \setlength{\tabcolsep}{3.5pt}
    \begin{tabular}{@{}lrrrrrrr@{}}
        \toprule
        & & & \multicolumn{2}{c}{Pairs} & & \multicolumn{2}{c}{Time} \\
        \cmidrule(lr){4-5}\cmidrule(l){7-8}
        Instance & Paths & Cand. & Greedy & ILP & Excess & Greedy ($\mu$s) & ILP (ms) \\
        \midrule
        B1 & 1 & 4 & 1 & 1 & 0\% & 8.73/18.4 & 10.3/12.7 \\
        B2 T0 & 1 & 1 & 1 & 1 & 0\% & 3.59/6.07 & 10.1/11.1 \\
        B2 T1 & 1 & 1 & 1 & 1 & 0\% & 3.51/4.56 & 10.1/11.8 \\
        B3 T0 & 1 & 2 & 1 & 1 & 0\% & 5.28/6.19 & 10.0/11.9 \\
        B3 T1 & 1 & 1 & 1 & 1 & 0\% & 3.60/4.58 & 9.89/11.6 \\
        \midrule
        AS1 & 6 & 4 & 2 & 2 & 0\% & 19.3/21.0 & 11.9/12.6 \\
        AS2 & 12 & 5 & 5 & 4 & 25\% & 41.9/50.9 & 10.1/10.6 \\
        AS3 & 16 & 8 & 6 & 4 & 50\% & 84.0/97.4 & 11.3/12.2 \\
        \bottomrule
    \end{tabular}
\end{table}

Both methods satisfy all modeled coverage requirements in the eight instances.
The greedy strategy matches the \ilp optimum in six instances, including all five derived from the network experiments.
In AS2 and AS3, it selects 25\% and 50\% more pairs, respectively.
The greedy strategy requires less computation time in all evaluated instances, with median times below 0.1~ms compared with approximately 10--12~ms for the \ilp reference.
For problems of this size, the difference is influenced by the overhead of constructing and solving the \ilp problem.
The results illustrate the trade-off between obtaining feasible allocations with low computational cost and minimizing the number of selected pairs.

\subsection{Answer to RQ1}

The outcomes of A1--A7, B1--B3, and C1--C4 match the oracle.
\kirane derives matching predicates from refinement knowledge and generates rules for heterogeneous security controls that enforce the evaluated prohibitions while preserving initial traffic decisions for the other tested traffic.
It selects suitable enforcement locations under different topology, forwarding, and management constraints and identifies unsupported or infeasible intents without producing incomplete restrictions for deployment.
Case A6 demonstrates that User-Agent restrictions can be supported through knowledge extensions without modifying the general refinement logic.
The greedy allocation strategy satisfies all evaluated coverage requirements and matches the \ilp optimum in six of the eight instances, with lower computation times in all instances.
    
    \section{RQ2: Adaptation}
    \label{sec:rq2}
    To answer RQ2, we evaluate how previously deployed enforcement adapts to successive CTI updates (E1) and changes in the network context (E2).

\subsection{E1: CTI-Driven Adaptation}

The E1 campaign comprises ten lifecycle states (L0--L9), covering the introduction of restrictions, shared enforcement, actionability changes, and withdrawal.
At each state, we compare the effective rules, ownership relationships, deployment bindings and verified configuration operations with the oracle.
Table~\ref{tab:lifecycle} summarizes the results, excluding pre-existing protections.
Operation counts refer to effective-rule additions and removals rather than individual device commands.

We use short identifiers to track independently managed \iocs throughout the campaign.
SRC-A and SRC-B represent two \iocs associated with the same source IP address, while DOM-A and DOM-B represent two \iocs associated with the same domain.
These additional identities are introduced under controlled experimental conditions to evaluate shared enforcement.
UA denotes the User-Agent indicator, and CNC-A denotes the destination-IP indicator qualified by a TCP port.
For each domain indicator, group expansion produces five policy instances but requires only two effective rules, one at each proxy.
An indicator is withdrawn once it satisfies the configured retirement threshold.

\begin{table*}[t]
    \centering\small
    \caption{CTI-driven adaptation (E1). $+$: \ioc added; $-$: \ioc withdrawn. Rule counts exclude pre-existing protections.}
    \label{tab:lifecycle}
    \begin{tabularx}{\textwidth}{@{}l>{\raggedright\arraybackslash}p{0.18\textwidth}rrr>{\raggedright\arraybackslash}X@{}}
        \toprule
        State & \ioc update & Rules & Adds & Removes & Verified outcome \\
        \midrule
        L0 & --- & 0 & 0 & 0 & Initial traffic decisions confirmed \\
        L1 & $+$SRC-A & 1 & 1 & 0 & Source IP blocked at Edge Firewall \\
        L2 & $+$UA & 2 & 1 & 0 & User-Agent blocked at WAF; SRC-A rule retained \\
        L3 & $+$DOM-A & 4 & 2 & 0 & Domain blocked at both proxies \\
        L4 & $+$DOM-B, $+$SRC-B & 4 & 0 & 0 & Three rules each shared by two IoCs; no duplicates \\
        L5 & $-$DOM-A & 4 & 0 & 0 & Both domain rules retained for DOM-B \\
        L6 & $-$SRC-A, $-$UA, $+$CNC-A & 4 & 1 & 1 & Source-IP rule retained for SRC-B; WAF rule removed; CNC-A rule installed \\
        L7 & $-$DOM-B & 2 & 0 & 2 & Both proxy rules removed; domain access restored \\
        L8 & no change, twice & 2 & 0 & 0 & Both rules retained; ownership unchanged \\
        L9 & $-$SRC-B, $-$CNC-A & 0 & 0 & 2 & Both firewall rules removed; tested initial state restored \\
        \midrule
        Total & & & 5 & 5 & All required operations verified; no unnecessary operations \\
        \bottomrule
    \end{tabularx}
\end{table*}

\textit{Shared enforcement.}
States L3 and L4 examine how independently managed \iocs can require the same deployed rules.
DOM-B shares the two proxy rules introduced for DOM-A, while SRC-B shares the Edge Firewall rule introduced for SRC-A.
Consequently, three effective rules are each required by two distinct \iocs without additional rule installations.
Ownership records distinguish their owners.

\textit{Actionability-driven withdrawal.}
At L5, controlled \cti evidence supplied to the revalidation procedure makes DOM-A non-actionable while DOM-B remains actionable.
The first evaluation increments the counter of successive non-actionable evaluations without changing ownership or deployed enforcement.
The second satisfies the configured threshold $\tau=2$, withdrawing DOM-A's enforcement requirements while retaining both proxy rules for DOM-B.
Configuration inspections and traffic probes confirm that the domain remains blocked without removing any rules.

\textit{Combined addition and withdrawal.}
L6 examines a transition involving both adding and removing restrictions.
Withdrawing SRC-A preserves the Edge Firewall rule required by SRC-B, whereas withdrawing UA removes the corresponding WAF rule because no remaining enforcement requirement needs it.
Introducing CNC-A installs a new rule at the Corporate Firewall.
The total number of effective rules remains unchanged, although their identities and ownership relationships evolve.
Configuration inspections and traffic probes confirm that source-IP filtering is preserved and the User-Agent restriction is removed.
Configuration inspection verifies the installation of the CNC-A rule; A2 and supplementary traffic probes corroborate its matching precision.

\textit{Idempotence and final withdrawal.}
At L7, withdrawing DOM-B removes both proxy rules and restores domain access.
At L8, processing the unchanged desired state twice produces no configuration operations and leaves the ownership records unchanged.
Withdrawing the remaining \iocs at L9 removes the last two effective rules, restoring the initial security configurations and tested traffic decisions.
Across the campaign, all five additions and five removals match the oracle, with no unnecessary configuration operations.

\textit{Withdrawal-order independence.}
A separate experiment reverses the withdrawal order of the domain \iocs.
Withdrawing DOM-B first changes only the ownership relationships, since DOM-A continues to require both proxy rules.
Withdrawing DOM-A subsequently removes both rules.
Configuration inspections and traffic probes confirm that the domain and its subdomains remain blocked while either indicator is actionable and become accessible again after final withdrawal, without affecting the tested unrelated traffic.
The experiment requires two additions and two removals, confirming that shared enforcement is preserved for both evaluated withdrawal orders.

\textit{Admission of new enforcement requirements.}
A complementary refinement experiment introduces a User-Agent indicator that cannot be enforced by an eligible control into an established intent containing a feasible compound IP--port predicate.
Refinement rejects the new requirement while preserving the previous rules, ownership relationships, and enforcement allocation.
Repeating refinement with unchanged inputs produces the same outcome, with no desired-state changes.

\subsection{E2: Network-Context Adaptation}

The E2 campaign examines how previously deployed enforcement adapts when the network context changes while the applicable security intents remain unchanged.
The three scenarios correspond to B1–B3 and retain the established deployment and its associated ownership and deployment records throughout each experiment.

For each scenario, we first refine the intent under the initial network context and verify the resulting deployment.
We then supply the updated network model and refine the same intent while retaining previously computed refinement knowledge.
Because allocation does not depend on the previous state, the resulting allocations, rule specifications, and ownership relationships coincide with those of cold refinement under the updated model, and match the oracle; the state determines only which configuration operations realize them.
The validation harness uses verified refinement results and \kirane's lifecycle-management mechanisms to determine and apply the required configuration changes.

Table~\ref{tab:context-adaptation} summarizes the verified changes in enforcement locations and the corresponding configuration operations.

\begin{table}[t]
    \centering\small
    \caption{Persistent network-context adaptation (E2). Operation counts refer to the transition between the two deployments.}
    \label{tab:context-adaptation}
    \begin{tabularx}{\columnwidth}{@{}lXrr@{}}
        \toprule
        Case & Enforcement transition & Adds & Removes \\
        \midrule
        E2.1 & Guest Firewall $\rightarrow$ Access Firewall & 1 & 1 \\
        E2.2 & Edge Firewall $\rightarrow$ Branch Firewall & 1 & 1 \\
        E2.3 & Guest Firewall $\rightarrow$ Edge Firewall & 1 & 1 \\
        \bottomrule
    \end{tabularx}
\end{table}

\textit{Additional enforcement point (E2.1).}
Activating an additional on-path firewall moves enforcement from the Guest Firewall to the Access Firewall, where the replacement rule is installed.
The greedy strategy recomputes the allocation for the updated network, independently of the previous state, and selects the Access Firewall.
The superseded rule is removed from the Guest Firewall.
Probes, packet captures and rule counters confirm enforcement on the updated path.

\textit{Forwarding-path change (E2.2).}
A forwarding-path change through the private WAN shifts traffic from the Edge Firewall to the Branch Firewall.
The adaptation procedure installs the required rule at the Branch Firewall and removes its counterpart from the Edge Firewall.
Traffic probes, packet captures, and rule counters confirm enforcement along the updated path.

\textit{Loss of control eligibility (E2.3).}
When the on-path Guest Firewall becomes ineligible for new-rule allocation, enforcement shifts to the Edge Firewall.
Routing and existing Guest Firewall protections remain unchanged, demonstrating adaptation to management constraints independently of forwarding changes.

\textit{Adaptation and deployment provenance.}
In all three scenarios, the matching conditions and ownership identities are preserved across reallocation, while the effective rules and their active deployment bindings reflect the updated enforcement locations.
Each transition requires exactly one addition and one removal.
Repeating refinement under the unchanged network context produces the same desired rules and ownership relationships.
Processing this unchanged desired state requires no further configuration operations.
Traffic probes confirm that the prohibited connections remain denied in the resulting deployments, while near-match traffic remains allowed.
Final withdrawal uses the updated deployment binding to remove the migrated rule and restore initial security configurations and tested traffic decisions in the updated network context.

\textit{Actionability-driven withdrawal after reallocation.}
In E2.2, we additionally evaluate the interaction between network-context adaptation and subsequent \cti evolution.
Following reallocation to the Branch Firewall, the first non-actionable evaluation leaves ownership and deployed enforcement unchanged.
The second satisfies the retirement threshold and triggers removal of the rule from the Branch Firewall rather than its former enforcement location.
Configuration inspections and traffic probes confirm withdrawal and restored connectivity.

Complementary logical experiments using simulated deployment outcomes introduce two independent owners of the rule migrated in E2.2 and evaluate both withdrawal orders.
In each case, withdrawing the first owner retains the migrated rule, while withdrawing the final owner results in a single planned removal targeting the updated deployment binding.
These results verify that shared ownership and selective withdrawal remain consistent after enforcement reallocation.

\textit{Infeasible network-context update.}
A complementary refinement experiment introduces an additional path on which no eligible control can enforce the complete matching predicate of an established requirement.
Refinement reports infeasibility and rejects the update, preserving the previous rule specifications, ownership relationships, and persistent refinement state, including those of an independent feasible intent.
Repeated processing produces the same outcome, while restoring the previous network context enables successful refinement.

\textit{Changes in applicable intents.}
Complementary refinement experiments remove and subsequently restore the intent prohibiting corporate users from accessing the malicious web destination, leaving refinement knowledge and network context unchanged.
Removing the intent reduces the number of effective rules from nine to seven and ownership relationships from twelve to seven, preserving all rules and owners associated with the remaining intents.
Restoring the intent reproduces the original effective rules and ownership relationships.
The persisted refinement outputs are consistent with those obtained through cold refinement of the corresponding intent sets.
Comparing the resulting desired states identifies only the two expected rule removals and subsequent additions.

\subsection{Answer to RQ2}

All ten E1 states (five additions and five removals) and the three E2 transitions match the oracle, with no unnecessary configuration operation: \kirane adapts deployed enforcement to changes in CTI knowledge and network conditions.
Successive \cti updates preserve rules still required by applicable security intents and remove those that are no longer required, including transitions involving shared enforcement and simultaneous addition and withdrawal of restrictions.
Changes in enforcement-point availability, forwarding paths, and control eligibility trigger corresponding updates to previously deployed rules while preserving their ownership identities and maintaining consistent deployment provenance.
Processing unchanged desired states requires no configuration operations, and subsequent withdrawal correctly targets the updated enforcement locations.
    
    \section{Discussion and Threats to Validity}
    \label{sec:discussion}
    The correctness of enforcement allocation depends on the accuracy and completeness of the supplied network and capability models.
An omitted traffic path or an inaccurate capability description may lead to an unsuitable allocation.
In particular, application-layer restrictions require the corresponding traffic attributes to be visible at the selected enforcement point.
\kirane relies on an externally supplied network model.
Automatically updating this model requires integration with network monitoring and management systems and is outside the scope of this work.
Packet traces and configuration inspections corroborate the evaluated modeled paths.

\emph{Scalability.}
The scalability of the overall refinement process remains to be evaluated.
Allocation is computed per intent (Algorithm~\ref{alg:refinement}), allowing parallel processing of individual allocations.
The greedy allocation cost per intent is polynomial in $|Q(h, C)|$, $|P(h, N)|$, and the number of eligible pairs.
Paths are bounded by each intent's scope, and enterprise networks are usually split into separately managed units, such as the one our validation models.
Additional indicators may increase the number of enforcement requirements, but identical rule specifications can share a single effective rule.

The experiments exercise packet filters, WAFs, and proxies with different matching capabilities and enforcement scopes across multiple security zones and alternative paths.
However, a single emulated network cannot represent the diversity and scale of production networks.
Traffic probes verified that security policies were correctly enforced along different network paths, including scenarios involving changes in traffic forwarding.
Simultaneous coverage of multiple paths was verified across the headquarters and branch proxy paths in A4, A6, and A7.
Allocation over multiple alternative paths within a single processing instance was assessed using synthetic instances.

The lifecycle experiments demonstrate consistency between applicable intents, effective rules, and deployed configurations after each completed configuration change.

\emph{Threat model and scope.}
The adversary is an external actor whose infrastructure or behavior is described by \cti; \kirane reduces exposure by denying matching traffic.
We trust \kirane, its repositories, the management channel, the security controls, and the supplied network and capability models.
\cti sources are assumed authentic but possibly inaccurate or stale; the revalidation policy $\rho$ withdraws enforcement requirements that are no longer actionable, and the evaluation exercises it with controlled observations.
Out of scope are poisoned \cti, evasion of individual matching engines, compromised controls, configuration changes performed outside \kirane, non-atomic transitions across controls, and recovery from deployment failures.
Even reliable \cti may be misinterpreted by generative AI during extraction; separating extraction from refinement allows the extracted knowledge to be validated before deployment, whereas refinement detects only unsupported or infeasible enforcement requirements and cannot establish fidelity to the original report.

Knowledge-driven extensibility is bounded by the constructs of the knowledge and capability models (attributes, operators, values, and conjunctions): new types of enforcement requirements are supported when they fit these constructs and the capabilities described for the available controls, whereas new constructs, such as the temporal condition of C1, require extending the refinement logic.

    \section{Related Work}
    \label{sec:related}
    Table~\ref{tab:related_criteria} compares the approaches reviewed here.

\begin{table}[t]
    \centering
    \caption{Comparison of approaches to adaptive refinement; the first three are previous work by the authors (\cfull{} supported, \chalf{} partially, \cnone{} not supported or out of scope, \cnr{} not reported).}
    \label{tab:related_criteria}
    \footnotesize
    \setlength{\tabcolsep}{4.1pt}
    \resizebox{\columnwidth}{!}{
        \begin{tabular}{@{}l@{\hspace{6pt}}ccc@{\hspace{8pt}}cccccccc@{\hspace{8pt}}c@{}}
            & \multicolumn{1}{c}{\rotcell{NFV~\cite{basile2019SecurityPolicyEnforcement}}}
            & \multicolumn{1}{c}{\rotcell{SCM~\cite{basile2026SecurityControlsModel}}}
            & \multicolumn{1}{c}{\rotcell{ICWE~\cite{bonfanti2026ThreatFirewallRules}}}
            & \multicolumn{1}{c}{\rotcell{SPT~\cite{lingga2024SecurityPolicyTranslator}}}
            & \multicolumn{1}{c}{\rotcell{React-VEREFOO~\cite{bringhenti2025AttackMitigation}}}
            & \multicolumn{1}{c}{\rotcell{Wang~\cite{wang2016PolicySpaceAnalysis}}}
            & \multicolumn{1}{c}{\rotcell{Molina Zarca~\cite{molinazarca2020SemanticOrchestration}}}
            & \multicolumn{1}{c}{\rotcell{BASTION~\cite{bernabemurcia2025BASTION}}}
            & \multicolumn{1}{c}{\rotcell{Cilium~\cite{ciliumPolicyMapOwnership}}}
            & \multicolumn{1}{c}{\rotcell{Citadel~\cite{yurekten2021Citadel}}}
            & \multicolumn{1}{c}{\rotcell{Cisco TID~\cite{ciscoThreatIntelligenceDirector}}}
            & \multicolumn{1}{c}{\rotcell{\textbf{\kirane}}} \\
            \midrule
            Compound predicates & \chalf & \chalf & \chalf & \cnr & \chalf & \chalf & \cnr & \cnr & \chalf & \cnr & \cnone & \cfull \\
            L3/L7 controls & \cfull & \cfull & \chalf & \chalf & \cnone & \cnr & \chalf & \chalf & \cnr & \chalf & \chalf & \cfull \\
            Multipath allocation & \chalf & \chalf & \cnone & \chalf & \cfull & \chalf & \chalf & \chalf & \cnone & \chalf & \cnone & \cfull \\
            Optimal allocation & \cnr & \cnr & \cnone & \chalf & \cfull & \chalf & \chalf & \chalf & \cnone & \cnr & \cnone & \chalf \\
            Shared-rule ownership & \cnr & \cnr & \cnr & \cnr & \cnr & \cnr & \cnone & \cnr & \cfull & \chalf & \chalf & \cfull \\
            Ownership after realloc. & \cnr & \cnr & \cnr & \cnr & \cnr & \cnr & \cnr & \cnr & \cnr & \cnr & \cnr & \cfull \\
            CTI-driven withdrawal & \cnone & \cnr & \cnr & \cnone & \cnone & \cnone & \cnone & \cnone & \cnone & \chalf & \cfull & \cfull \\
            Conflict resolution & \cnr & \cnr & \cnr & \cnr & \cnr & \cnr & \cfull & \chalf & \cnr & \cnr & \cnr & \cnone \\
            \bottomrule
        \end{tabular}\hspace{0.6cm}
    }
\end{table}

\subsection{Policy refinement and adaptive network enforcement}

Policy hierarchies, goal-driven refinement, and decomposition lay the foundation for deriving concrete security policies~\cite{moffett1993PolicyHierarchies,bandara2004PolicyRefinement,craven2010PolicyRefinementDecomposition}.
Firmato generates distributed firewall configurations from a global policy and network topology~\cite{bartal1999FirmatoToolkit}, while Cheminod et al.\ combine access-control refinement with verification and repair of existing configurations~\cite{cheminod2019PolicyRefinementVerification}.

In distributed networks, policy refinement also involves deciding where to enforce policies.
The Security Policy Translator (SPT) translates policies through automatically derived mappings between YANG models and accommodates model extensions.
It formulates capability-based Network Security Function (NSF) selection as a set-cover problem, comparing greedy selection with linear programming~\cite{lingga2024SecurityPolicyTranslator}.
Wang et al.\ use multidimensional policy spaces and a greedy set-cover strategy to distribute security rules across network nodes.
They adapt enforcement to policy and flow-space changes, maintaining rule-to-node mappings and reusing previous allocations~\cite{wang2016PolicySpaceAnalysis}.
Rule placement in software-defined networks distributes rules across switches under table-size constraints~\cite{yu2010DIFANE,moshref2013vCRIB,kang2013OneBigSwitch}; our allocation is a set-cover problem of the same kind, with control capabilities and traffic visibility as eligibility constraints.

Basile et al.\ combine knowledge-based policy interpretation with topology- and capability-aware enforcement allocation in Network Functions Virtualization (NFV) networks~\cite{basile2019SecurityPolicyEnforcement}.
Their approach supports compatible function replacement and re-refinement following policy or network changes, favoring allocations close to existing configurations.
The \scm formalizes individual security-control capabilities and their translation mappings, providing the foundation for path- and capability-aware refinement and recipe-driven incident response~\cite{basile2026SecurityControlsModel}.
Settanni et al.\ adapt deployed Kubernetes security chains to new requirements triggered by security events~\cite{settanni2024DynamicProvisioning}.

\subsection{Configuration synthesis, verification and reconfiguration}

When security policies change, existing configurations must be adapted to enforce the policies that currently apply.
VEREFOO synthesizes formally verified and optimized distributed packet-filter configurations~\cite{bringhenti2023VEREFOO}.
React-VEREFOO extends this approach to reconfigure deployed firewalls in response to changes in security requirements, including those derived from Intrusion Detection System (IDS) observations.
It identifies added, retained, and deleted requirements and uses MaxSMT to reconfigure affected network areas while satisfying the target requirements and favoring reuse of existing allocations and rules~\cite{bringhenti2025AttackMitigation}.
Automatic post-attack unblocking and extension to web application firewalls are left as future work.
Related studies address verified self-reconfiguration in Software-Defined Networking (SDN)-aware IoT networks~\cite{bringhenti2022PolicyBasedEnforcement} and detection and resolution of firewall-policy violations in SDN~\cite{hu2014FlowGuard}.

Managing changes to existing enforcement also involves retaining information about previous orchestration decisions.
Dynamic Multi-Method Allocation selects allocation strategies and maintains pending and enforced policies with policy-level traceability~\cite{roblesenciso2025DynamicAllocation}.
PALANTIR manages security-enabler lifecycles through finite-state remediation workflows~\cite{compasti2023Palantir}.
BASTION combines capability-specific refinement methods and context-aware selection of orchestration strategies.
It maintains enforcement plans associated with \mspl policies, instance identifiers of deployed services, and dependencies governing configuration and removal~\cite{bernabemurcia2025BASTION}.

Molina Zarca et al.\ combine semantic conflict detection with context-aware security orchestration, maintaining links between policies, configurations, and enforcement locations.
Their approach treats equivalent L4 filtering policies as redundancy conflicts and does not enforce the new policy in such cases~\cite{molinazarca2020SemanticOrchestration}.
In our setting, equivalent restrictions may originate from independent enforcement requirements that cease to apply at different times.
When these enforcement requirements lead to the same effective rule, we retain both as owners so that withdrawing one does not remove enforcement still required by the other.

Other approaches track the relationships between policies and enforcement at different levels of abstraction.
ProvIntent provides diagnostic provenance by linking evolving intents to network changes and flow-rule activities, tracing intent recompilation and reinstallation performed by ONOS~\cite{ujcich2020ProvIntent}.
Cilium tracks the owners of endpoint policy-map entries and retains an entry upon owner removal if other owners still require it~\cite{ciliumPolicyMapOwnership}.
Enforcing a requirement is not bound to a fixed location: reallocation changes the rules it needs, so ownership must follow the resulting allocation (Section~\ref{sec:framework:state}).

Adapting enforcement may also require resolving conflicts between security policies~\cite{alshaer2005FirewallPolicyConflicts}.
Intent-driven network isolation addresses conflicting requirements through verification and harmonization~\cite{pizzato2026IntentIsolation}.
Established policy-combining semantics include those in XACML~\cite{oasis2013XACML30}, while firewall-policy studies consider precedence based on specificity, recency, or authority~\cite{hu2012FirewallPolicyAnomalies}.
Our solution relies on a supplied composition strategy, and we do not claim to have designed a novel one.

\subsection{CTI-driven enforcement and lifecycle management}

Changes in \cti may introduce new security restrictions or render existing ones obsolete.
Settanni et al.\ translate contextualized threat-remediation recipes into executable security playbooks~\cite{settanni2023ThreatRemediation}, while our earlier work leverages taxonomic semantic relations for \cti extraction and neuro-symbolic filtering-rule generation~\cite{bonfanti2026ThreatFirewallRules}.
Palo Alto Networks External Dynamic Lists and FortiGate threat feeds update \ioc collections referenced by security policies~\cite{paloaltoExternalDynamicLists,fortinetExternalThreatFeed}.
OpenC2 and CACAO standardize defensive commands and security playbooks~\cite{oasis2019OpenC2,oasis2023CACAO}, but rule derivation and enforcement placement are outside their scope.

Citadel extends \cti models with abstract courses of action and instantiates them through modular defense services, considering \cti confidence, topology, and organizational assets.
Its denylist service tracks deployed flows through identifiers and expiration notifications, avoids redundant installations, and uses idle timeouts to remove flow rules~\cite{yurekten2021Citadel}.
In our approach, withdrawing an enforcement requirement depends on whether the corresponding \cti continues to justify enforcement under configured actionability criteria.

Cisco Threat Intelligence Director (TID) retains shared observables following source deletion or indicator expiration if other references remain.
Retaining an observable does not necessarily preserve its blocking behavior, since its inherited settings may change.
Although TID detects complex indicator patterns, blocking operates on individual observables~\cite{ciscoThreatIntelligenceDirector}.
Our approach instead manages the lifecycle of configuration rules that preserve the complete matching conditions of each prohibition, including combinations of traffic attributes.

\subsection{Advances in adaptive policy refinement}

Table~\ref{tab:related_criteria} compares the approaches; \kirane allocates greedily rather than optimally and relies on a supplied composition strategy instead of resolving policy conflicts.
Existing approaches adapt deployed configurations, track enforcement dependencies, and manage shared enforcement.
We address changes to the rules needed by an applicable enforcement requirement after a new refinement decision, while previously installed rules may still be required by others.

Building on our earlier work on knowledge-based policy refinement, security capability modeling, and \cti extraction, \kirane derives complete matching predicates for applicable security intents from structured refinement knowledge.
It uses network and security capability models to allocate enforcement to eligible controls along relevant paths.
New types of enforcement requirements can be supported through knowledge generated from \cti without modifying the general refinement logic.
By maintaining ownership and deployment records across refinement steps, \kirane preserves the protections still needed after withdrawal or reallocation.
    
    \section{Conclusion}
    \label{sec:conclusions}
    We presented a knowledge-driven adaptive refinement approach that derives enforcement requirements from intents and available knowledge and determines where they can be enforced in heterogeneous networks; its rule-ownership model records, for each deployed rule, the enforcement requirements it serves and where it is enforced.
Generated knowledge allows new matching conditions to be supported without modifying the general refinement logic.

We instantiated the approach in \kirane for CTI-informed prohibition intents and evaluated it in an emulated enterprise network.
The experiments demonstrated correct enforcement, identification of unsupported or infeasible intents, and knowledge-driven extensibility.
Changes in CTI and network conditions led to the adaptation of deployed enforcement, preserving shared protections and selectively withdrawing obsolete rules.
Processing unchanged desired states required no configuration operations.

Future work includes extending \kirane to cross-domain scenarios, supporting additional knowledge categories and policy semantics, and improving allocation optimization and conflict management.
Further research will investigate operational feedback for refinement, formal modeling of enforcement changes to anticipate service disruptions and security risks, and trustworthy generative AI to extend the Refiner's interpretative capabilities.
    
    \bibliographystyle{IEEEtran}
    \bibliography{bibliography}

@article{moffett1993PolicyHierarchies,
  author       = {Moffett, Jonathan D. and Sloman, Morris S.},
  title        = {Policy hierarchies for distributed systems management},
  journal      = {IEEE J. Sel. Areas Commun.},
  volume       = {11},
  number       = {9},
  pages        = {1404--1414},
  month        = dec,
  year         = {1993},
  doi          = {10.1109/49.257932},
}

@article{lupu1999PolicyConflicts,
  author       = {Lupu, Emil C. and Sloman, Morris},
  title        = {Conflicts in policy-based distributed systems management},
  journal      = {IEEE Trans. Softw. Eng.},
  volume       = {25},
  number       = {6},
  pages        = {852--869},
  month        = {Nov./Dec.},
  year         = {1999},
  doi          = {10.1109/32.824414},
}

@inproceedings{bandara2004PolicyRefinement,
  author       = {Bandara, Arosha K. and Lupu, Emil C. and Moffett, Jonathan D. and Russo, Alessandra},
  title        = {A goal-based approach to policy refinement},
  booktitle    = {Proc. 5th IEEE Int. Workshop Policies Distrib. Syst. Netw. (POLICY)},
  address      = {Yorktown Heights, NY, USA},
  pages        = {229--239},
  month        = jun,
  year         = {2004},
  doi          = {10.1109/POLICY.2004.1309175},
}

@inproceedings{craven2010PolicyRefinementDecomposition,
  author       = {Craven, Robert and Lobo, Jorge and Lupu, Emil C. and Russo, Alessandra and Sloman, Morris},
  title        = {Decomposition techniques for policy refinement},
  booktitle    = {Proc. Int. Conf. Netw. Service Manag. (CNSM)},
  address      = {Niagara Falls, ON, Canada},
  pages        = {72--79},
  month        = oct,
  year         = {2010},
  doi          = {10.1109/CNSM.2010.5691331},
}

@article{han2012PolicyLanguages,
  author       = {Han, Weili and Lei, Chang},
  title        = {A survey on policy languages in network and security management},
  journal      = {Comput. Netw.},
  volume       = {56},
  number       = {1},
  pages        = {477--489},
  month        = jan,
  year         = {2012},
  doi          = {10.1016/j.comnet.2011.09.014},
}

@inproceedings{bartal1999FirmatoToolkit,
  author       = {Bartal, Yair and Mayer, Alain and Nissim, Kobbi and Wool, Avishai},
  title        = {{Firmato}: {A} novel firewall management toolkit},
  booktitle    = {Proc. IEEE Symp. Secur. Privacy (S\&P)},
  address      = {Oakland, CA, USA},
  pages        = {17--31},
  month        = may,
  year         = {1999},
  doi          = {10.1109/SECPRI.1999.766714},
}

@article{alshaer2004FirewallPolicies,
  author       = {Al-Shaer, Ehab S. and Hamed, Hazem H.},
  title        = {Modeling and management of firewall policies},
  journal      = {IEEE Trans. Netw. Service Manag.},
  volume       = {1},
  number       = {1},
  pages        = {2--10},
  month        = apr,
  year         = {2004},
  doi          = {10.1109/TNSM.2004.4623689},
}

@article{wool2004FirewallErrors,
  author       = {Wool, Avishai},
  title        = {A quantitative study of firewall configuration errors},
  journal      = {Computer},
  volume       = {37},
  number       = {6},
  pages        = {62--67},
  month        = jun,
  year         = {2004},
  doi          = {10.1109/MC.2004.2},
}

@article{alshaer2005FirewallPolicyConflicts,
  author       = {Al-Shaer, Ehab S. and Hamed, Hazem H. and Boutaba, Raouf and Hasan, Masum Z.},
  title        = {Conflict classification and analysis of distributed firewall policies},
  journal      = {IEEE J. Sel. Areas Commun.},
  volume       = {23},
  number       = {10},
  pages        = {2069--2084},
  month        = oct,
  year         = {2005},
  doi          = {10.1109/JSAC.2005.854119},
}

@inproceedings{xie2005StaticReachability,
  author       = {Xie, Geoffrey G. and Zhan, Jibin and Maltz, David A. and Zhang, Hui and Greenberg, Albert and Hj{\'a}lmt{\'y}sson, G{\'\i}sli and Rexford, Jennifer},
  title        = {On static reachability analysis of {IP} networks},
  booktitle    = {Proc. IEEE INFOCOM},
  address      = {Miami, FL, USA},
  volume       = {3},
  pages        = {2170--2183},
  month        = mar,
  year         = {2005},
  doi          = {10.1109/INFCOM.2005.1498492},
}

@techreport{scarfone2009FirewallPolicy,
  author       = {Scarfone, Karen and Hoffman, Paul},
  title        = {Guidelines on firewalls and firewall policy},
  institution  = {National Institute of Standards and Technology},
  type         = {NIST Special Publication},
  number       = {800-41 Rev. 1},
  address      = {Gaithersburg, MD, USA},
  month        = sep,
  year         = {2009},
  doi          = {10.6028/NIST.SP.800-41r1},
}

@article{hu2012FirewallPolicyAnomalies,
  author       = {Hu, Hongxin and Ahn, Gail-Joon and Kulkarni, Ketan},
  title        = {Detecting and resolving firewall policy anomalies},
  journal      = {IEEE Trans. Dependable Secure Comput.},
  volume       = {9},
  number       = {3},
  pages        = {318--331},
  month        = {May/Jun.},
  year         = {2012},
  doi          = {10.1109/TDSC.2012.20},
}

@inproceedings{kazemian2012HeaderSpaceAnalysis,
  author       = {Kazemian, Peyman and Varghese, George and McKeown, Nick},
  title        = {Header space analysis: {Static} checking for networks},
  booktitle    = {Proc. 9th USENIX Symp. Netw. Syst. Des. Implement. (NSDI)},
  address      = {San Jose, CA, USA},
  pages        = {113--126},
  month        = apr,
  year         = {2012},
  url          = {https://www.usenix.org/conference/nsdi12/technical-sessions/presentation/kazemian},
}

@article{basile2017ReachabilityAnalysis,
  author       = {Basile, Cataldo and Canavese, Daniele and Pitscheider, Christian and Lioy, Antonio and Valenza, Fulvio},
  title        = {Assessing network authorization policies via reachability analysis},
  journal      = {Comput. Electr. Eng.},
  volume       = {64},
  pages        = {110--131},
  month        = nov,
  year         = {2017},
  doi          = {10.1016/j.compeleceng.2017.02.019},
}

@article{li2019NetworkVerificationTesting,
  author       = {Li, Yahui and Yin, Xia and Wang, Zhiliang and Yao, Jiangyuan and Shi, Xingang and Wu, Jianping and Zhang, Han and Wang, Qing},
  title        = {A survey on network verification and testing with formal methods: {Approaches} and challenges},
  journal      = {IEEE Commun. Surveys Tuts.},
  volume       = {21},
  number       = {1},
  pages        = {940--969},
  month        = {1st Quart.},
  year         = {2019},
  doi          = {10.1109/COMST.2018.2868050},
}

@inproceedings{moens2014VNFPPlacement,
  author       = {Moens, Hendrik and De Turck, Filip},
  title        = {{VNF-P}: {A} model for efficient placement of virtualized network functions},
  booktitle    = {Proc. 10th Int. Conf. Netw. Service Manag. (CNSM)},
  address      = {Rio de Janeiro, Brazil},
  pages        = {418--423},
  month        = nov,
  year         = {2014},
  doi          = {10.1109/CNSM.2014.7014205},
}

@article{valenza2018PolicySpecification,
  author       = {Valenza, Fulvio and Lioy, Antonio},
  title        = {User-oriented network security policy specification},
  journal      = {J. Internet Serv. Inf. Secur.},
  volume       = {8},
  number       = {2},
  pages        = {33--47},
  month        = may,
  year         = {2018},
  doi          = {10.22667/JISIS.2018.05.31.033},
}

@article{basile2019SecurityPolicyEnforcement,
  author       = {Basile, Cataldo and Valenza, Fulvio and Lioy, Antonio and L{\'o}pez, Diego R. and Pastor Perales, Antonio},
  title        = {Adding support for automatic enforcement of security policies in {NFV} networks},
  journal      = {IEEE/ACM Trans. Netw.},
  volume       = {27},
  number       = {2},
  pages        = {707--720},
  month        = apr,
  year         = {2019},
  doi          = {10.1109/TNET.2019.2895278},
}

@article{cheminod2019PolicyRefinementVerification,
  author       = {Cheminod, Manuel and Durante, Luca and Seno, Lucia and Valenza, Fulvio and Valenzano, Adriano},
  title        = {A comprehensive approach to the automatic refinement and verification of access control policies},
  journal      = {Comput. Secur.},
  volume       = {80},
  pages        = {186--199},
  month        = jan,
  year         = {2019},
  doi          = {10.1016/j.cose.2018.09.013},
}

@article{bringhenti2022PolicyBasedEnforcement,
  author       = {Bringhenti, Daniele and Yusupov, Jalolliddin and Molina Zarca, Alejandro and Valenza, Fulvio and Sisto, Riccardo and Bernal Bernab{\'e}, Jorge and Skarmeta, Antonio},
  title        = {Automatic, verifiable and optimized policy-based security enforcement for {SDN}-aware {IoT} networks},
  journal      = {Comput. Netw.},
  volume       = {213},
  note         = {{Art. no. 109123}},
  month        = aug,
  year         = {2022},
  doi          = {10.1016/j.comnet.2022.109123},
}

@article{bringhenti2023VEREFOO,
  author       = {Bringhenti, Daniele and Marchetto, Guido and Sisto, Riccardo and Valenza, Fulvio and Yusupov, Jalolliddin},
  title        = {Automated firewall configuration in virtual networks},
  journal      = {IEEE Trans. Dependable Secure Comput.},
  volume       = {20},
  number       = {2},
  pages        = {1559--1576},
  month        = {Mar./Apr.},
  year         = {2023},
  doi          = {10.1109/TDSC.2022.3160293},
}

@article{compasti2023Palantir,
  author       = {Compasti{\'e}, Maxime and L{\'o}pez Mart{\'\i}nez, Antonio and Fern{\'a}ndez, Carolina and Gil P{\'e}rez, Manuel and Tsarsitalidis, Stylianos and Xylouris, George and Mlakar, Izidor and Kourtis, Michail-Alexandros and {\v{S}}afran, Valentino},
  title        = {{PALANTIR}: {An} {NFV}-based security-as-a-service approach for automating threat mitigation},
  journal      = {Sensors},
  volume       = {23},
  number       = {3},
  note         = {{Art. no. 1658}},
  month        = feb,
  year         = {2023},
  doi          = {10.3390/s23031658},
}

@article{bringhenti2024AutomationSurvey,
  author       = {Bringhenti, Daniele and Marchetto, Guido and Sisto, Riccardo and Valenza, Fulvio},
  title        = {Automation for network security configuration: {State} of the art and research trends},
  journal      = {ACM Comput. Surv.},
  volume       = {56},
  number       = {3},
  note         = {{Art. no. 57}},
  month        = mar,
  year         = {2024},
  doi          = {10.1145/3616401},
}

@article{lingga2024SecurityPolicyTranslator,
  author       = {Lingga, Patrick and Jeong, Jaehoon and Yang, Jinhyuk and Kim, Jeonghyeon},
  title        = {{SPT}: {Security} policy translator for network security functions in cloud-based security services},
  journal      = {IEEE Trans. Dependable Secure Comput.},
  volume       = {21},
  number       = {6},
  pages        = {5156--5169},
  month        = {Nov./Dec.},
  year         = {2024},
  doi          = {10.1109/TDSC.2024.3371788},
}

@article{bringhenti2025AttackMitigation,
  author       = {Bringhenti, Daniele and Pizzato, Francesco and Sisto, Riccardo and Valenza, Fulvio},
  title        = {Autonomous attack mitigation through firewall reconfiguration},
  journal      = {Int. J. Netw. Manag.},
  volume       = {35},
  number       = {1},
  note         = {{Art. no. e2307}},
  month        = {Jan./Feb.},
  year         = {2025},
  doi          = {10.1002/nem.2307},
}

@article{roblesenciso2025DynamicAllocation,
  author       = {Robles-Enciso, Alberto and Bernab{\'e} Murcia, Jos{\'e} Manuel and Molina Zarca, Alejandro and Skarmeta G{\'o}mez, Antonio},
  title        = {Dynamic multi-method allocation for intent-based security orchestration},
  journal      = {J. Netw. Syst. Manag.},
  volume       = {33},
  number       = {1},
  note         = {{Art. no. 21}},
  year         = {2025},
  doi          = {10.1007/s10922-024-09896-8},
}

@article{basile2026SecurityControlsModel,
  author       = {Basile, Cataldo and Gatti, Gabriele and Settanni, Francesco},
  title        = {A formal model of security controls' capabilities and its applications to policy refinement and incident management},
  journal      = {IEEE Trans. Netw.},
  volume       = {34},
  pages        = {1659--1673},
  year         = {2026},
  doi          = {10.1109/TON.2025.3629574},
}

@article{pizzato2026IntentIsolation,
  author       = {Pizzato, Francesco and Bringhenti, Daniele and Sisto, Riccardo and Valenza, Fulvio},
  title        = {Intent-driven network isolation for the cloud computing continuum},
  journal      = {J. Netw. Syst. Manag.},
  volume       = {34},
  number       = {1},
  note         = {{Art. no. 6}},
  year         = {2026},
  doi          = {10.1007/s10922-025-09986-1},
}

@inproceedings{wagner2016MISP,
  author       = {Wagner, Cynthia and Dulaunoy, Alexandre and Wagener, G{\'e}rard and Iklody, Andras},
  title        = {{MISP}: {The} design and implementation of a collaborative threat intelligence sharing platform},
  booktitle    = {Proc. ACM Workshop Inf. Sharing Collaborative Secur. (WISCS)},
  address      = {Vienna, Austria},
  pages        = {49--56},
  month        = oct,
  year         = {2016},
  doi          = {10.1145/2994539.2994542},
}

@misc{iklody2018DecayingIndicators,
  author       = {Iklody, Andras and Wagener, G{\'e}rard and Dulaunoy, Alexandre and Mokaddem, Sami and Wagner, Cynthia},
  title        = {Decaying indicators of compromise},
  year         = {2018},
  note         = {arXiv:1803.11052},
  url          = {https://arxiv.org/abs/1803.11052},
}

@article{ramsdale2020CTIFormats,
  author       = {Ramsdale, Andrew and Shiaeles, Stavros and Kolokotronis, Nicholas},
  title        = {A comparative analysis of cyber-threat intelligence sources, formats and languages},
  journal      = {Electronics},
  volume       = {9},
  number       = {5},
  note         = {{Art. no. 824}},
  month        = may,
  year         = {2020},
  doi          = {10.3390/electronics9050824},
}

@inproceedings{settanni2023ThreatRemediation,
  author       = {Settanni, Francesco and Regano, Leonardo and Basile, Cataldo and Lioy, Antonio},
  title        = {A model for automated cybersecurity threat remediation and sharing},
  booktitle    = {Proc. IEEE 9th Int. Conf. Netw. Softwarization (NetSoft)},
  address      = {Madrid, Spain},
  pages        = {492--497},
  month        = jun,
  year         = {2023},
  doi          = {10.1109/NetSoft57336.2023.10175486},
}

@inproceedings{bonfanti2026ThreatFirewallRules,
  author       = {Bonfanti, Chiara and Colaiacomo, Davide and Cagliero, Luca and Basile, Cataldo},
  title        = {From threat intelligence to firewall rules: {Semantic} relations in hybrid {AI} agent and expert system architectures},
  booktitle    = {Proc. 26th Int. Conf. Web Eng. (ICWE)},
  series       = {Lecture Notes in Computer Science},
  volume       = {16625},
  pages        = {182--190},
  address      = {Lyon, France},
  month        = jun,
  year         = {2026},
  doi          = {10.1007/978-3-032-29372-5_13},
}

@inproceedings{li2019ReadingTeaLeaves,
  author       = {Li, Vector Guo and Dunn, Matthew and Pearce, Paul and McCoy, Damon and Voelker, Geoffrey M. and Savage, Stefan and Levchenko, Kirill},
  title        = {Reading the tea leaves: {A} comparative analysis of threat intelligence},
  booktitle    = {Proc. 28th USENIX Secur. Symp.},
  address      = {Santa Clara, CA, USA},
  pages        = {851--867},
  month        = aug,
  year         = {2019},
  url          = {https://www.usenix.org/conference/usenixsecurity19/presentation/li},
}

@article{wygant1989CLIPS,
  author       = {Wygant, Robert M.},
  title        = {{CLIPS}---{A} powerful development and delivery expert system tool},
  journal      = {Comput. Ind. Eng.},
  volume       = {17},
  number       = {1--4},
  pages        = {546--549},
  year         = {1989},
  doi          = {10.1016/0360-8352(89)90121-6},
}

@incollection{binz2014TOSCA,
  author       = {Binz, Tobias and Breitenb{\"u}cher, Uwe and Kopp, Oliver and Leymann, Frank},
  title        = {{TOSCA}: {Portable} automated deployment and management of cloud applications},
  booktitle    = {Advanced Web Services},
  editor       = {Bouguettaya, Athman and Sheng, Quan Z. and Daniel, Florian},
  publisher    = {Springer},
  address      = {New York, NY, USA},
  pages        = {527--549},
  year         = {2014},
  doi          = {10.1007/978-1-4614-7535-4_22},
}

@inproceedings{naylor2014CostOfS,
  author       = {Naylor, David and Finamore, Alessandro and Leontiadis, Ilias and Grunenberger, Yan and Mellia, Marco and Munaf{\`o}, Maurizio and Papagiannaki, Konstantina and Steenkiste, Peter},
  title        = {The cost of the ``{S}'' in {HTTPS}},
  booktitle    = {Proc. 10th ACM Int. Conf. Emerg. Netw. Exp. Technol. (CoNEXT)},
  address      = {Sydney, NSW, Australia},
  pages        = {133--140},
  month        = dec,
  year         = {2014},
  doi          = {10.1145/2674005.2674991},
}

@inproceedings{durumeric2017HTTPSInterception,
  author       = {Durumeric, Zakir and Ma, Zane and Springall, Drew and Barnes, Richard and Sullivan, Nick and Bursztein, Elie and Bailey, Michael and Halderman, J. Alex and Paxson, Vern},
  title        = {The security impact of {HTTPS} interception},
  booktitle    = {Proc. Netw. Distrib. Syst. Secur. Symp. (NDSS)},
  address      = {San Diego, CA, USA},
  month        = feb,
  year         = {2017},
  doi          = {10.14722/ndss.2017.23456},
}

@manual{w3c2013PROVDM,
  title        = {{PROV-DM}: {The} {PROV} Data Model},
  howpublished = {W3C Recommendation},
  month        = {Apr. 30,},
  year         = {2013},
  url          = {https://www.w3.org/TR/2013/REC-prov-dm-20130430/},
}

@manual{oasis2021STIX21,
  title        = {{STIX} Version 2.1},
  howpublished = {OASIS Standard},
  month        = {Jun. 10,},
  year         = {2021},
  url          = {https://docs.oasis-open.org/cti/stix/v2.1/os/stix-v2.1-os.html},
}

@misc{paloaltoExternalDynamicLists,
  author       = {{Palo Alto Networks}},
  title        = {Policy object: {External} dynamic lists},
  howpublished = {Palo Alto Networks Network Security Documentation},
  note         = {{Accessed: Nov. 5, 2026}},
  url          = {https://docs.paloaltonetworks.com/network-security/security-policy/administration/objects/external-dynamic-lists},
}

@misc{fortinetExternalThreatFeed,
  author       = {{Fortinet}},
  title        = {Threat feeds},
  howpublished = {FortiGate/FortiOS 7.4.5 Administration Guide},
  note         = {{Accessed: Aug. 28, 2026}},
  url          = {https://docs.fortinet.com/document/fortigate/7.4.5/administration-guide/9463/threat-feeds},
}

@misc{ciscoThreatIntelligenceDirector,
  author       = {{Cisco Systems, Inc.}},
  title        = {Threat intelligence director},
  howpublished = {Cisco Secure Firewall Management Center Device Configuration Guide, Release 7.6},
  note         = {{Accessed: Nov. 5, 2026}},
  url          = {https://www.cisco.com/c/en/us/td/docs/security/secure-firewall/management-center/device-config/760/management-center-device-config-76/advanced-access-tid.html},
}

@article{chvatal1979GreedySetCover,
  author       = {Chv{\'a}tal, V{\'a}clav},
  title        = {A greedy heuristic for the set-covering problem},
  journal      = {Math. Oper. Res.},
  volume       = {4},
  number       = {3},
  pages        = {233--235},
  year         = {1979},
  month        = aug,
  doi          = {10.1287/moor.4.3.233},
}

@inproceedings{hu2014FlowGuard,
  author       = {Hu, Hongxin and Han, Wonkyu and Ahn, Gail-Joon and Zhao, Ziming},
  title        = {{FLOWGUARD}: {Building} robust firewalls for software-defined networks},
  booktitle    = {Proc. ACM SIGCOMM Workshop Hot Topics Softw. Defined Netw. (HotSDN)},
  address      = {Chicago, IL, USA},
  pages        = {97--102},
  year         = {2014},
  month        = aug,
  doi          = {10.1145/2620728.2620749},
}

@manual{oasis2013XACML30,
  title        = {{eXtensible Access Control Markup Language (XACML) Version 3.0}},
  howpublished = {OASIS Standard},
  month        = {Jan. 22,},
  year         = {2013},
  url          = {https://docs.oasis-open.org/xacml/3.0/xacml-3.0-core-spec-os-en.html},
}

@techreport{paine2023IoCLifecycle,
  author       = {Paine, K. and Whitehouse, O. and Sellwood, J. and Shaw, A.},
  title        = {Indicators of compromise ({IoCs}) and their role in attack defence},
  institution  = {IETF},
  type         = {RFC},
  number       = {9424},
  year         = {2023},
  month        = aug,
  doi          = {10.17487/RFC9424},
  url          = {https://www.rfc-editor.org/rfc/rfc9424},
}

@inproceedings{settanni2024DynamicProvisioning,
  author       = {Settanni, Francesco and Zamponi, Alessandro and Basile, Cataldo},
  title        = {Dynamic security provisioning for cloud-native networks: {An} intent-based approach},
  booktitle    = {Proc. IEEE Int. Conf. Cyber Security and Resilience (CSR)},
  address      = {London, U.K.},
  pages        = {321--328},
  year         = {2024},
  month        = sep,
  doi          = {10.1109/CSR61664.2024.10679397},
}

@article{wang2016PolicySpaceAnalysis,
  author       = {Wang, Xiang and Shi, Weiqi and Xiang, Yang and Li, Jun},
  title        = {Efficient network security policy enforcement with policy space analysis},
  journal      = {IEEE/ACM Trans. Netw.},
  volume       = {24},
  number       = {5},
  pages        = {2926--2938},
  month        = oct,
  year         = {2016},
  doi          = {10.1109/TNET.2015.2502402},
}

@article{molinazarca2020SemanticOrchestration,
  author       = {Molina Zarca, Alejandro and Bagaa, Miloud and Bernal Bernabe, Jorge and Taleb, Tarik and Skarmeta, Antonio F.},
  title        = {Semantic-aware security orchestration in {SDN/NFV}-enabled {IoT} systems},
  journal      = {Sensors},
  volume       = {20},
  number       = {13},
  note         = {{Art. no. 3622}},
  year         = {2020},
  doi          = {10.3390/s20133622},
}

@article{bernabemurcia2025BASTION,
  author       = {Bernab{\'e} Murcia, Jos{\'e} Manuel and Zarca, Alejandro M. and Sk{\'a}rmeta, Antonio},
  title        = {{BASTION}: Beyond automated service and security orchestration for next-generation networks},
  journal      = {Comput. Netw.},
  volume       = {267},
  note         = {{Art. no. 111352}},
  month        = jul,
  year         = {2025},
  doi          = {10.1016/j.comnet.2025.111352},
}

@inproceedings{ujcich2020ProvIntent,
  author       = {Ujcich, Benjamin E. and Bates, Adam and Sanders, William H.},
  title        = {Provenance for intent-based networking},
  booktitle    = {Proc. IEEE Conf. Network Softwarization (NetSoft)},
  address      = {Ghent, Belgium},
  pages        = {195--199},
  year         = {2020},
  doi          = {10.1109/NetSoft48620.2020.9165519},
}

@misc{ciliumPolicyMapOwnership,
  author       = {{Cilium Project}},
  title        = {Endpoint policy map state: {mapstate.go}},
  howpublished = {Cilium source code, version v1.14.2},
  note         = {{Accessed: Dec. 1, 2026}},
  url          = {https://github.com/cilium/cilium/blob/v1.14.2/pkg/policy/mapstate.go},
}

@article{yurekten2021Citadel,
  author       = {Y{\"u}rekten, {\"O}zg{\"u}r and Demirci, Mehmet},
  title        = {{Citadel}: Cyber threat intelligence assisted defense system for software-defined networks},
  journal      = {Comput. Netw.},
  volume       = {191},
  note         = {{Art. no. 108013}},
  month        = may,
  year         = {2021},
  doi          = {10.1016/j.comnet.2021.108013},
}

@inproceedings{yu2010DIFANE,
  author       = {Yu, Minlan and Rexford, Jennifer and Freedman, Michael J. and Wang, Jia},
  title        = {Scalable flow-based networking with {DIFANE}},
  booktitle    = {Proc. ACM SIGCOMM},
  address      = {New Delhi, India},
  pages        = {351--362},
  year         = {2010},
  doi          = {10.1145/1851182.1851224},
}

@inproceedings{moshref2013vCRIB,
  author       = {Moshref, Masoud and Yu, Minlan and Sharma, Abhishek and Govindan, Ramesh},
  title        = {Scalable rule management for data centers},
  booktitle    = {Proc. USENIX Symp. Networked Syst. Des. Implementation (NSDI)},
  address      = {Lombard, IL, USA},
  year         = {2013},
}

@inproceedings{kang2013OneBigSwitch,
  author       = {Kang, Nanxi and Liu, Zhenming and Rexford, Jennifer and Walker, David},
  title        = {Optimizing the ``one big switch'' abstraction in software-defined networks},
  booktitle    = {Proc. ACM Conf. Emerging Netw. Experiments Technol. (CoNEXT)},
  address      = {Santa Barbara, CA, USA},
  pages        = {13--24},
  year         = {2013},
  doi          = {10.1145/2535372.2535373},
}

@manual{oasis2019OpenC2,
  title        = {{Open Command and Control (OpenC2) Language Specification Version 1.0}},
  howpublished = {OASIS Committee Specification},
  month        = jul,
  year         = {2019},
  url          = {https://docs.oasis-open.org/openc2/oc2ls/v1.0/oc2ls-v1.0.html},
}

@manual{oasis2023CACAO,
  title        = {{CACAO Security Playbooks Version 2.0}},
  howpublished = {OASIS Committee Specification 01},
  month        = nov,
  year         = {2023},
  url          = {https://docs.oasis-open.org/cacao/security-playbooks/v2.0/security-playbooks-v2.0.html},
}

\end{document}